\PassOptionsToPackage{unicode}{hyperref}
\PassOptionsToPackage{hyphens}{url}
\documentclass[
  australian,
  11pt,
  a4paper,
]{article}
\usepackage{xcolor}
\usepackage[margin=25mm]{geometry}
\usepackage{amsmath,amssymb}
\usepackage{iftex}
\ifPDFTeX
  \usepackage[T1]{fontenc}
  \usepackage[utf8]{inputenc}
  \usepackage{textcomp} 
\else 
  \usepackage{unicode-math} 
  \defaultfontfeatures{Scale=MatchLowercase}
  \defaultfontfeatures[\rmfamily]{Ligatures=TeX,Scale=1}
\fi
\usepackage{lmodern}
\ifPDFTeX\else
\fi
\IfFileExists{upquote.sty}{\usepackage{upquote}}{}
\IfFileExists{microtype.sty}{
  \usepackage[]{microtype}
  \UseMicrotypeSet[protrusion]{basicmath} 
}{}
\makeatletter
\@ifundefined{KOMAClassName}{
  \IfFileExists{parskip.sty}{%
    \usepackage{parskip}
  }{
    \setlength{\parindent}{0pt}
    \setlength{\parskip}{6pt plus 2pt minus 1pt}}
}{
  \KOMAoptions{parskip=half}}
\makeatother
\usepackage{graphicx}
\makeatletter
\newsavebox\pandoc@box
\newcommand*\pandocbounded[1]{
  \sbox\pandoc@box{#1}%
  \Gscale@div\@tempa{\textheight}{\dimexpr\ht\pandoc@box+\dp\pandoc@box\relax}%
  \Gscale@div\@tempb{\linewidth}{\wd\pandoc@box}%
  \ifdim\@tempb\p@<\@tempa\p@\let\@tempa\@tempb\fi
  \ifdim\@tempa\p@<\p@\scalebox{\@tempa}{\usebox\pandoc@box}%
  \else\usebox{\pandoc@box}%
  \fi%
}
\def\fps@figure{htbp}
\makeatother
\NewDocumentCommand\citeproctext{}{}

\makeatletter
 \let\@cite@ofmt\@firstofone
 \def\@biblabel#1{}
 \def\@cite#1#2{{#1\if@tempswa , #2\fi}}
\makeatother
\newlength{\cslhangindent}
\newlength{\csllabelwidth}
\newenvironment{CSLReferences}[2] 
 {\begin{list}{}{%
  \setlength{\itemindent}{0pt}
  \setlength{\leftmargin}{0pt}
  \setlength{\parsep}{0pt}
  \ifodd #1
   \setlength{\leftmargin}{\cslhangindent}
   \setlength{\itemindent}{-1\cslhangindent}
  \fi
  \setlength{\itemsep}{#2\baselineskip}}}
 {\end{list}}
\usepackage{calc}

\ifLuaTeX
\usepackage[bidi=basic,shorthands=off,]{babel}
\else
\usepackage[bidi=default,shorthands=off,]{babel}
\fi
\ifLuaTeX
  \usepackage{selnolig} 
\fi
\providecommand{\tightlist}{%
  \setlength{\itemsep}{0pt}\setlength{\parskip}{0pt}}
\usepackage{float}
\usepackage{longtable,booktabs,array,calc}
\usepackage{bookmark}
\IfFileExists{xurl.sty}{\usepackage{xurl}}{} 
\hypersetup{
  pdftitle={A Language for Composing Multi-Agent Protocols},
  pdfauthor={Hugo O\textquotesingle Connor Anuna Research Cooperative hugo@anuna.io},
  pdflang={en-AU},
  hidelinks,
  pdfcreator={LaTeX via pandoc}}

\title{A Language for Composing Multi-Agent Protocols}
\author{Hugo O\textquotesingle Connor\\
Anuna Research Cooperative\\
hugo@anuna.io}
\date{}

\begin{document}
\maketitle
\begin{abstract}
CBCL (from ``The Common Business Communication Language'' (McCarthy
1982)) is a language for agents to define, teach, and create distributed
stateful objects at runtime within open, adversarial networks, without
the requirement of a central authority or agreement upon the global
order of messages. We formalise accountability as the capacity to fully
recognise messages that violate an agreed protocol and to correctly
attribute blame. Given the eventual delivery of signed messages to a
common verifier and a shared, content-addressed protocol definition that
stays within the bounds of decidability, CBCL detects equivocation with
strong eventual consistency. These guarantees concern the public
protocol behaviour, not whether the claims made in compliant
interactions are a truthful reflection of the world or if the effects of
those interactions may cause benefit or harm. However, when protocol
definitions admit unrestricted Type-0 grammars, no general terminating
procedure can decide whether an arbitrary message belongs to the
specified protocol language and what behaviour it will induce for all
possible inputs. Protocol decidability is therefore a necessary
condition for building systems that act in accordance with some
specified intent, rather than systems which later reveal the presence of
``Weird Machines'' (Bratus 2009).
\end{abstract}

\par\penalty0

\section{Introduction}\label{introduction}

Large Language Models (LLMs) are general-purpose machines that users can
elicit with natural language to perform tasks that the software
designers may not have specified or even anticipated. Indeed, various
neural network architectures have the capacity to implement any
arbitrary algorithm. A Transformer can use the output token sequence it
generates as the tape of a Turing machine (Pérez, Barceló, and
Marinkovic 2021). Users discover new model capabilities through
elicitation and compose software components to create new behaviours.
This productive capacity does not require the model to identify the
language that its valid outputs are a subset of. In a formal learning
model, an LLM can eventually generate valid unseen strings from an
unknown language (J. Kleinberg and Mullainathan 2024). Thus there is a
distinction between a model that generates valid outputs and the
capability to recover a complete description of the language those
outputs belong to. This means that an agent's ability to produce valid
messages does not establish that it can fully recognise which incoming
messages are also valid.

Composition makes this distinction a security concern. The message
passed from one model's output becomes another model's input. It is at
this boundary between components, in the sending and receiving of
messages, that failure can arise; failure to communicate. Failure to
recognise before acting upon input messages is the most common source of
all catalogued software vulnerabilities (DARPA 2025). Exploits serve as
constructive proofs of the existence of strange and radiant machines,
weird machines that are latent computation borrowed and exercised by
such crafted input as to cause behaviours not intended by the programs'
authors or by their users (Sassaman, Patterson, Bratus, and Shubina
2011). By Rice's theorem, no recogniser can determine in advance the
arbitrary semantic behaviour that messages in the full expressiveness of
the recursively enumerable language class may induce in a universal
computer (Rice 1953).

Input message verification, therefore, requires a formal
language-theoretic approach (Sassaman et al. 2013), to ensure that the
input language may be fully recognised before processing. Multi-agent
systems similarly compose through the exchange of messages between
agents as actors (Hewitt, Bishop, and Steiger 1973). Agents may satisfy
interaction constraints locally yet produce joint behaviour that does
not (Singh and Chopra 2010). Secure composition of systems of
interacting LLM agents, software components and people, is a
foundational challenge.

\subsection{Alignment in Open Multi-Agent
Systems}\label{alignment-in-open-multi-agent-systems}

AI Alignment research investigates ways to ensure that AI systems act in
accordance with their intended purpose and with human values. For this
paper, we take a narrow definition of alignment to ask whether or not
the defined semantic properties of a system's behaviour are enforceable
by its implementation in software. To be trusting is to be vulnerable to
the actions of another party. Trustworthiness is a response to that
vulnerability, the vulnerability to care for what matters to others, to
act dependably and honestly to fulfil that responsibility (Thompson
2025). Enforceable behavioural obligations provide a technical
foundation for the fulfilment of those responsibilities. Accountability
provides a feedback loop to correct harmful behaviours and initiate
corrective action under agreed protocols.

The broader endeavour of AI alignment covers many complementary
questions about whose values are represented in these desired
behaviours, how those values are specified, enacted and monitored,
whether that expression in its operation as a software system captures
the intended purpose, and what regulatory mechanisms exist for
correction or redress. Those important questions are outside the scope
of this paper.

Open multi-agent systems consist of heterogeneous agents acting upon the
expressed goals of many people and many organisations whose interests
may differ and conflict. Agents need not share an implementation or
share objectives. Networks without a member admission policy must
operate on the presumption that some agents will seek to fulfil
objectives harmful to other agents or that undermine the network itself.
Agents cannot rely upon claims about how other agents will behave that
rest on opaque internal beliefs and intentions. We adopt the social view
of agency that grounds interactions in the public, observable
commitments made between participants (Singh 1998; Wooldridge 1998)
reconciled against a trace of messages, rather than internal mental
attitudes.

At population scale, systems of many interacting agents have the
potential for reality-shaping coordination (Chopra et al. 2025), with
real-time, dynamic protocol updates responding to pressures from the
environment. The correctness of coordination depends on whether the
particular individual actors or group attain the knowledge that their
tasks require (Halpern and Moses 1990). Protocols establish what each
actor's obligations are for the production and consumption of messages
to satisfy this goal. These promises extend beyond message exchange to
agreement on the rules of the interaction. The shared protocol
definitions become an artefact for coordination.

\subsection{Runtime Protocol
Adaptation}\label{runtime-protocol-adaptation}

Protocols for open, multi-agent systems cannot specify every useful
interaction in advance. The requirements for an open-ended language,
where agents could interact without pre-arrangement, were conceived by
John McCarthy as ``the Common Business Communication Language''
(McCarthy 1982). Writing in 1975, McCarthy imagined a future where
computers from separate organisations could talk to each other directly,
to achieve shared goals. The World Wide Web realised several of these
ambitions by enabling independently developed systems to exchange
information across organisations through URIs for identifying resources,
HTTP for information retrieval and requests, and HTML for representing
linked documents and interactive forms (Berners-Lee et al. 1994).
Run-time knowledge sharing among agents was a goal of The Knowledge
Query and Manipulation Language (KQML), designed under the ARPA
Knowledge Sharing Initiative in the 1990s (Finin et al. 1994). Through
these efforts, a common set of desiderata emerged about agent
communication languages relating to form, content, semantics,
implementation, networking, environment and reliability (Mayfield,
Labrou, and Finin 1995). Its successor, the FIPA Agent Communication
Language (FIPA-ACL), standardised the message structure and a fixed
library of communicative acts with formal semantics (Foundation for
Intelligent Physical Agents 2002a, 2002b). KQML and FIPA-ACL, whilst
being decidable protocols, left the definition and adoption of new
performatives to agreement outside the core protocol, and both assume
message ordering.

Current LLM-based systems such as the Model Context Protocol (MCP)
(Anthropic 2024) have chosen the full expressivity of recursively
enumerable input messages to achieve extensibility at the cost of
safety. When an agent follows instructions embedded in untrusted
content, an indirect prompt injection can redirect its tool use and even
propagate to other agents, as ClawWorm demonstrated in a controlled
OpenClaw testbed (Greshake et al. 2023; Zhang et al. 2026). This
trade-off between runtime extensibility and protocol safety is the
design challenge we have sought to address. CBCL constrains the
structure, authorship, causal order and state effects of messages. It
does not, by itself, prevent a model from following instructions carried
in a well-formed text field; that requires typed message fields and host
enforcement (Section 7.3). CBCL provides in-band extensibility, agents
teach each other new protocols, these new protocols progress as finite
expansions of a set of sub-grammars, staying in the decidable class of a
deterministic, context-free language. But what is adaptation in the
context of an agent communication language and why is it desirable?

Adaptation is how a system changes its behaviour in response to its
environment in ways that improve its ability to function or survive
(Bar-Yam 1997). Language is itself adaptable; vocabulary and grammar
evolve to express new distinctions and forms of interaction (The ``Five
Graces Group'' et al. 2009). Holland's broadcast language is a formal
language for defining interaction rules. A system's representation of
its environment is embodied by rules that recognise signals and produce
signals that activate other rules. As these rules themselves can be
modified and recombined through an adaptive process, the system can
evolve the distinctions and connections that it uses to represent and
respond to the world (Holland 1992). The vision of autonomic computing
laid out a path to dealing with the ever-growing crisis of software
complexity through self-managing software components that could take
action to fulfil higher-order goals; to automatically configure,
optimise, heal and protect themselves (Kephart and Chess 2003). The
control loop of an autonomic component monitors, analyses, plans and
executes over a shared knowledge base responding to sensors and acting
on effectors.

More recently Levin explores the computational boundaries of coherent
biological agents with the Test-Operate-Test-Exit cognitive control loop
(Miller, Galanter, and Pribram 1960). Primitive agents communicate via
bioelectric signals, evolving into more complex organisms that also have
agency with a capacity for goal-directedness and increasingly
self-referential feedback loops (Levin 2019). As these organisms become
more complex they are able to direct behaviour towards goals over a
greater range and reach across time and space. Signalling between
components thus provides a basis for collective organisation and, in
Levin's account, the ``cognitive glue'' of scale-free cognition (Levin
2023), intelligence at multiple scales. This motivates our study into
the design of communication protocols as a mechanism for agents to
organise and adapt their collective behaviour.

\subsection{Contributions and Scope}\label{contributions-and-scope}

CBCL is a message content type for the runtime definition of
``dialects'', interaction protocols with specified public meaning and
decidable checks that agents can teach, learn and use for multi-party
coordination. These interaction protocols do not require consensus on
message ordering or any central authority. Agents locally check and
validate protocol conformance from the messages they receive. As new
interaction dialects are adopted at runtime, the protocol stays within
the bounds of decidability. The contribution is a language and formal
discipline for correct by construction, composable and safe multi-party
message protocols. Independently developed agents can adapt their means
of coordination at runtime. Four key results provide the technical
substance of this contribution. This paper presents the design and
formal guarantees, an empirical evaluation is future work.

\begin{figure}
\centering
\includegraphics[width=1\linewidth,height=\textheight,keepaspectratio,alt={CBCL's stratified admission model organises speech acts into nested domains of recognition L\_E, authentication S, causal acceptance A, deriving state from the accepted acts A while preserving deterministic, context-free recognition as agents extend the language.}]{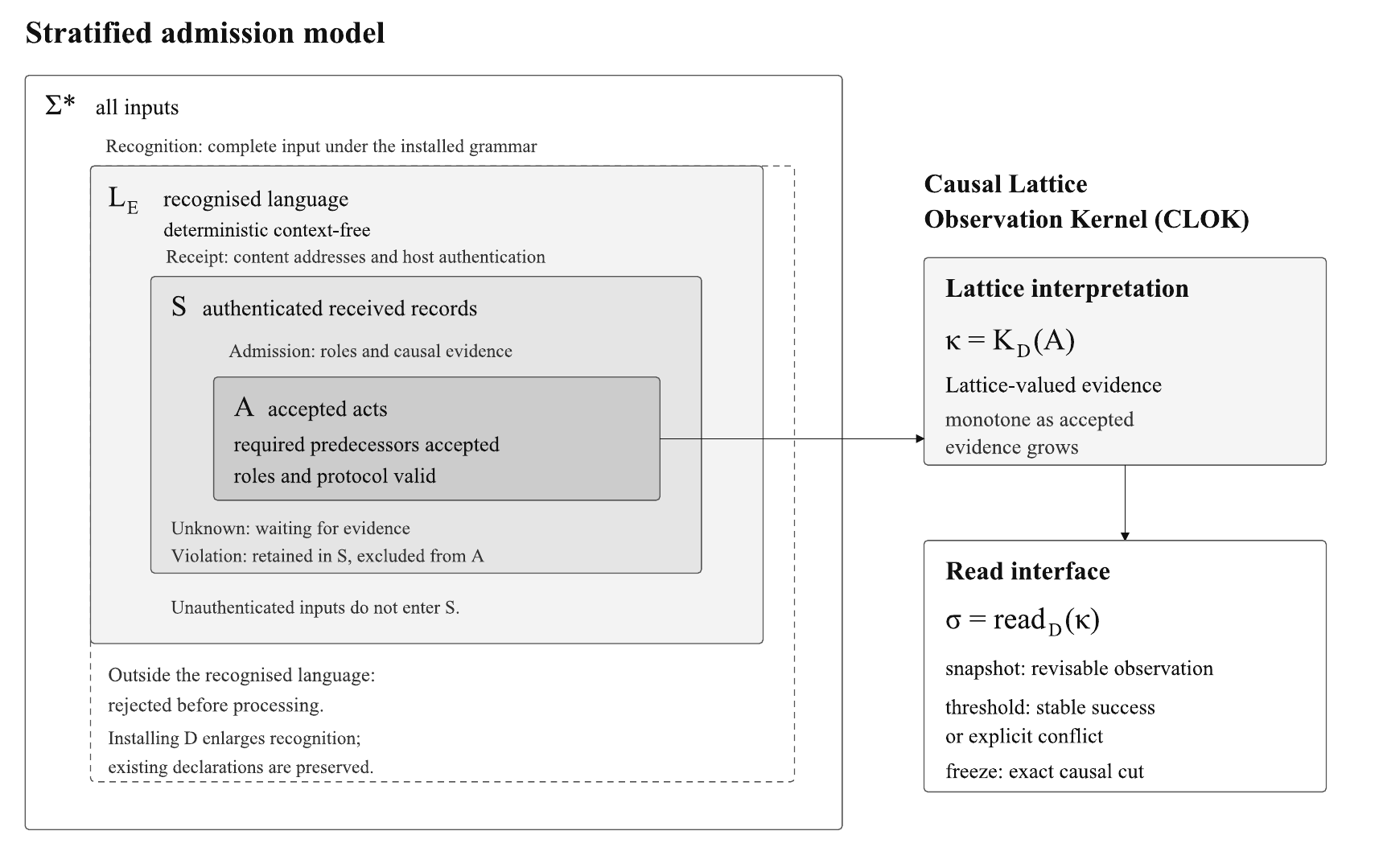}
\caption{CBCL's stratified admission model organises speech acts into
nested domains of recognition \(L_E\), authentication \(S\), causal
acceptance \(A\), deriving state from the accepted acts \(A\) while
preserving deterministic, context-free recognition as agents extend the
language.}\label{fig:chain}
\end{figure}

Firstly, full recognition of the protocol is preserved through the
extension of the language. Installing a new dialect produces a finite,
deterministic pushdown recogniser. While deterministic, context-free
grammars are not closed under union in general (Ginsburg and Greibach
1966), CBCL's `lang' keyword (Flatt 2012) followed by a unique dialect
name forms a prefix-free partition, with no additional lookahead beyond
LL(1) to access the chosen sub-grammar. Installation ensures the
expansion terminates within suitable resource-bounds. Agents can
introduce protocols within a language whose structural recognition
remains decidable with installation checks.

Secondly, we show that when participants combine the stores of the
messages they've accepted, the union of those stores conforms to the
shared protocol. Each participant accepts a message as valid only after
receiving its required predecessor messages and locally checking the
protocol. These messages form a Merkle directed acyclic graph (DAG),
with content-addressed predecessor references to messages that have
happened before (Lamport 1978). If a message is neither valid nor a
violation, it remains in a pending ``unknown'' state, from Kleene's
3-valued logic, to represent a partial computation (Kleene 1952). The
classic knowledge-of-choice precondition of endpoint projection from
choreography programming (Montesi 2013) becomes a local check each
participant can perform (Honda, Yoshida, and Carbone 2016). No clocks,
channels, message ordering or authority are required to verify
conformance. This is developed into a role layer, with roles bound at
runtime to specific cryptographic identities and each agent its own
choreographer. Additionally, causal sequencing and message shapes are
defined in the dialect and are enforceable by each participant at
runtime.

Thirdly, a dialect definition serves as the contract for executable
public semantics. The dialect declares how the accepted set of messages
determines application state, giving replicas with the same accepted
message set identical observations. Each dialect may carry a state
clause to describe the semantics. The CBCL state kernel is based on the
LVar parallel calculus for deterministic-by-construction computation on
lattice-based data structures (Kuper and Newton 2013). The Causal
Lattice Observation Kernel (CLOK) computes state from a selection of the
admitted message set, distinguishing revisable snapshots, stable
threshold results, and exact reads over frozen causal cuts. The state
kernel and Byzantine resource-bounded model are mechanised in Lean over
arbitrary executions. The bounded-counter proof establishes safety and
refinement to authorised, funded business operations. A separate model
establishes conditional liveness under the assumption of fairness and
eventual delivery. The bounded-counter enables concurrent spending of a
limited resource while preserving a floor and optional ceiling,
tolerating up to f Byzantine validators in a committee of 3f+1, even
when account owners submit conflicting spends (Balegas et al. 2015).

Fourthly, we show that execution of the dialect has an explicit
refinement path to the intended application behaviour. Following Abadi
and Lamport's refinement mapping framework (Abadi and Lamport 1988), we
relate concrete steps of the protocol to an independently specified
abstract business machine. Each concrete step implements a permitted
operation on the abstract state machine, or leaves the state unchanged.
The typed state kernel has general correctness proofs and conditional
strong eventual consistency given fairness and eventual message
delivery.

\section{Related Work}\label{related-work}

\par\penalty0

\subsection{Foundations of the Stratified Admission
Model}\label{stratified-admission}

The stratified admission model combines several concepts from
distributed systems, formal language theory, programming language
semantics, and multi-agent systems. Each admission stage applies
deterministic checks that are monotone with respect to the available
evidence under a fixed dialect, assignment of participants to roles, and
the authentication context.

\begingroup
\renewcommand{\arraystretch}{1.15}
\begin{longtable}[]{@{}
  >{\raggedright\arraybackslash}p{(\linewidth - 6\tabcolsep) * \real{0.1600}}
  >{\raggedright\arraybackslash}p{(\linewidth - 6\tabcolsep) * \real{0.2300}}
  >{\raggedright\arraybackslash}p{(\linewidth - 6\tabcolsep) * \real{0.2700}}
  >{\raggedright\arraybackslash}p{(\linewidth - 6\tabcolsep) * \real{0.3400}}@{}}
\toprule\noalign{}
\begin{minipage}[b]{\linewidth}\raggedright
Boundary
\end{minipage} & \begin{minipage}[b]{\linewidth}\raggedright
What it reads
\end{minipage} & \begin{minipage}[b]{\linewidth}\raggedright
What it yields
\end{minipage} & \begin{minipage}[b]{\linewidth}\raggedright
Prior framework
\end{minipage} \\
\midrule\noalign{}
\endhead
\bottomrule\noalign{}
\endlastfoot
\(\Sigma^* \to L_E\) & Bytes against the installed grammar & Decidable
recognition, preserved under extension & Language theoretic security
(Sassaman et al. 2013) \\
\midrule
\(L_E \to S\) & Authenticated receipt & Records as a grow-only set and
as evidence & Tamper-evident logs and accountability (Haeberlen,
Kouznetsov, and Druschel 2007) \\
\midrule
\(S \to A\), roles & Sender against the cast of participant roles & Who
may say what, per endpoint & Multiparty session types and projection
(Honda, Yoshida, and Carbone 2008) \\
\midrule
\(S \to A\), citations & Predecessors against accepted history & Causal
order without a clock, three-valued Valid/ Violation/ Unknown verdict &
Information protocols (Singh 2011; Singh and Chopra 2010); causal
histories (Schwarz and Mattern 1994) \\
\midrule
\(A \to \sigma\) & Accepted acts, fixed dialect and read policy &
Lattice evidence; snapshots, thresholds and causal freezes & LVars
(Kuper and Newton 2013); CRDTs (Shapiro et al. 2011); CALM and BloomL
(Hellerstein and Alvaro 2019; Conway et al. 2012) \\
\end{longtable}
\endgroup

The following summarises the functions described above, from recognition
to state observation.

\subsection{\texorpdfstring{Full Recognition:
\(\Sigma^* \to L_E\)}{Full Recognition: \textbackslash Sigma\^{}* \textbackslash to L\_E}}\label{full-recognition-sigma-to-l_e}

The Language Theoretic Security programme began with the goal of
formalising and understanding the causes of software insecurity, to
progress towards computers we can trust. A common cause of software
vulnerability identified by the programme is the failure to correctly
handle input. By applying formal language theory to input handling, the
key finding is that parser failures are a failure to specify a formal
grammar of the input language and a failure to restrict the class of
that input language to the decidable Type 1, Type 2 or Type 3 class.
This is the key insight from Chomsky's hierarchy of language grammars,
that limiting the grammar also limits the computational power of the
recogniser (Chomsky 1959). Type 0 languages are the recursively
enumerable type, where a recogniser has the computing power equivalent
to all possible computable functions. Deciding whether or not a Type 0
input will halt is the halting problem and more generally Rice's theorem
generalises this to show all non-trivial semantic properties of an
arbitrary program are undecidable. Therefore, Type 0 input cannot be
fully recognised, meaning that malicious input can cause the parser to
fail to halt or it could cause unexpected computation. The question of
whether or not to reject or accept certain inputs cannot be fully known.
Decidability of the protocol language then becomes an essential
requirement, especially when accepting inputs that are untrusted.

\begin{figure}
\centering
\includegraphics[width=1\linewidth,height=\textheight,keepaspectratio,alt={Communication and public protocol conformance, adapted from Shannon's general communication system (Shannon 1948, fig. 1).}]{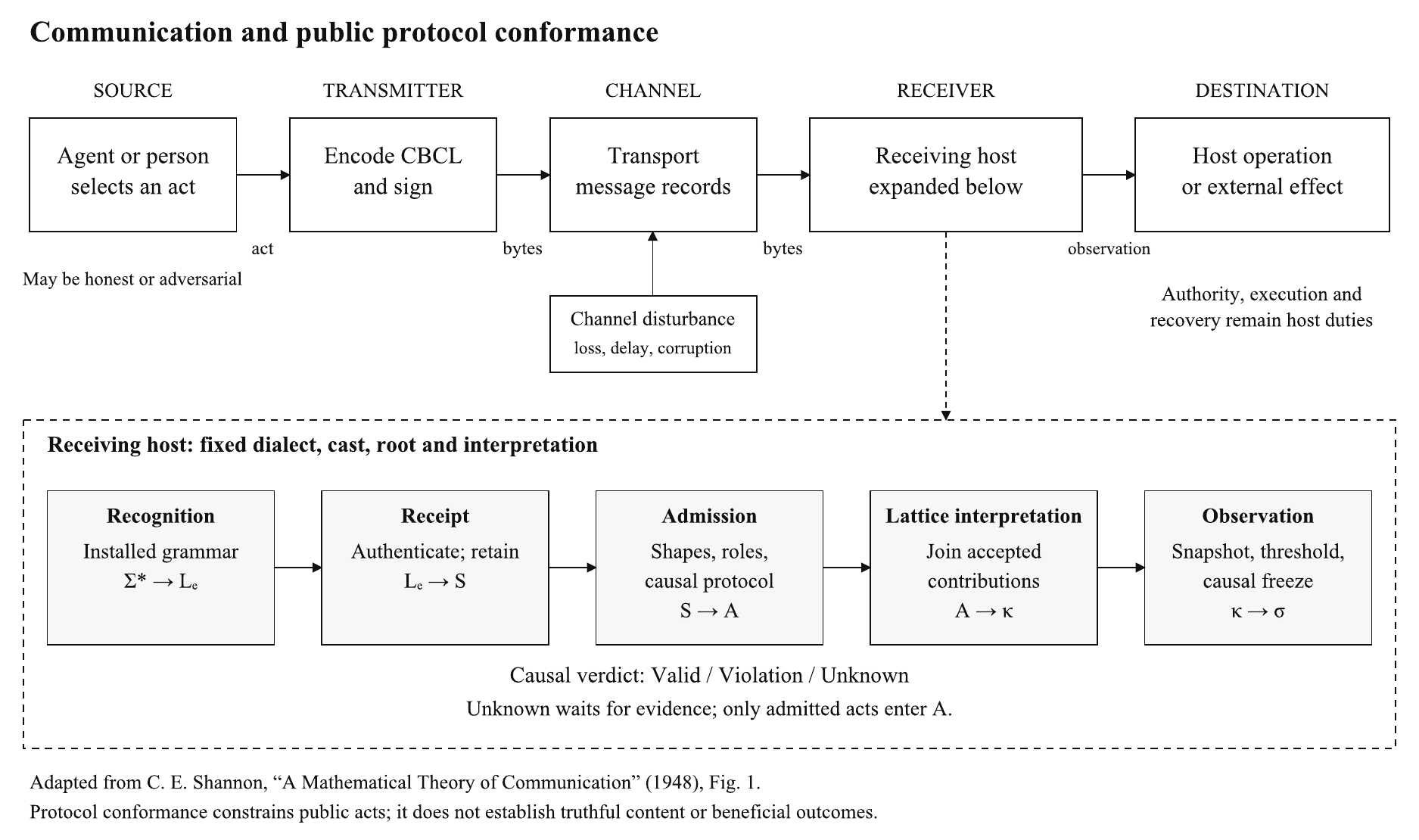}
\caption{Communication and public protocol conformance, adapted from
Shannon's general communication system (Shannon 1948, fig.
1).}\label{fig:shannon-cbcl}
\end{figure}

\subsection{\texorpdfstring{Authenticated Receipt:
\(L_E \to S\)}{Authenticated Receipt: L\_E \textbackslash to S}}\label{authenticated-receipt-l_e-to-s}

Verifiable data structures let an agent check cryptographic commitments
to verify message integrity. A cryptographic hash function takes a
message and produces a digest that, in its ideal form, is
non-invertible. This means the output digest has resistance to colliding
with the digest of other inputs and pre-image resistance to an attacker
recreating the input from the digest. One such construction using hashes
is a Merkle commitment. A Merkle commitment recursively hashes child
commitments into a root that commits to the tree's contents, providing a
causal lineage and a self-verifying, immutable data structure. CBCL
extends this principle across messages. Each message's content address
commits to its predecessor references, so the accepted message history
forms a causal, Merkle DAG (Sanjuán et al. 2020). Messages are first
canonicalised in order to deterministically force the CBCL forms into a
single, correct representation. These authenticated message receipts
establish the cryptographic identity of the sender for attribution. We
make the usual computational and trust assumptions about the
cryptographic primitives used for authenticated receipt. The
cryptographic layer sits outside CBCL, allowing users to select
cryptographic algorithms that suit their use case, with multikey
(Longley et al. 2025) and multihash (Benet and Sporny 2023) addressing
different algorithms to enable interoperability.

Authenticated, tamper-evident receipt of messages provides the
non-repudiable evidence for agents to detect and expose the faulty or
malicious behaviour of their peers (Haeberlen, Kouznetsov, and Druschel
2007). This is a foundation for accountability.

\subsection{\texorpdfstring{Role Conformance:
\(S \to A\)}{Role Conformance: S \textbackslash to A}}\label{role-conformance-s-to-a}

Multiparty session types connect a global interaction protocol to the
local obligations of each participant (Honda, Yoshida, and Carbone
2008). Endpoint projection is the step that derives the local
obligations from the global description (Carbone, Honda, and Yoshida
2007). Choreography programming turns these specifications into a
programming language that compiles the correct local program from the
global program (Montesi 2013). For asynchronous, multiparty protocols,
the compiled local programs are deadlock-free by construction (Carbone
and Montesi 2013). These guarantees rely upon the participants trusting
the choreography compiler to issue correct local programs and that each
participant run those programs honestly.

CBCL makes endpoint projection a deterministic function based on the
dialect, the message history of each participant and the roles cast in a
given thread. Each participant derives its own local monitor.
Equivocating participants cannot alter the verdicts reached by agents
who follow their own local monitors. The classic ``knowledge-of-choice''
requirement for participants to know which branch the message thread has
taken can be considered causally local, ``myopic'', if the participant
can check its obligations exclusively from the messages they alone send
or receive. Given causal locality, compatible message histories,
eventual message delivery, local verification corresponds to conformance
with the global protocol. Dialect installation checks for role layer
enactability ensuring safety and attribution, while liveness depends on
fair participation and delivery.

\subsection{\texorpdfstring{Causal Evidence:
\(S \to A\)}{Causal Evidence: S \textbackslash to A}}\label{causal-evidence-s-to-a}

Information-based protocols for multi-agent systems centre on the data
flow between agents expressed in the incoming and outgoing information
requirements of message types. In Singh's Blindingly Simple Protocol
Language (BSPL) this is explicitly tied to message causality; the
incoming information requirements a message declares are also the
requirements for its causal predecessors (Singh 2011). CBCL makes causal
protocols explicit via dialect-specific protocol definitions.
Content-addressed message citations form a causal Merkle DAG. A citation
is evidence of Lamport's happened-before relation (Lamport 1978), since
a message can only commit the hash of a predecessor message that already
exists. As Merkle commitments accumulate, message histories that are
closed under citation form a poset antimatroid (Korte, Lovász, and
Schrader 1991). Each message in a causal protocol commits to the
content-addressed hash reference of valid predecessor messages.
Merkle-CRDTs use this approach to create both a logical clock and a
dissemination layer for replicated data types (Sanjuán et al. 2020).
CBCL requires message authentication and admission checks, to establish
which messages are valid, before including those messages in the
accepted message set.

\subsection{\texorpdfstring{State Observation:
\(A \to \sigma\)}{State Observation: A \textbackslash to \textbackslash sigma}}\label{state-observation-a-to-sigma}

CBCL's observations about state have a lineage in deterministic
parallelism and replicated data types. Marlow, Newton and Peyton Jones
introduced the Par monad for deterministic parallel computation, with
IVars as the write-once cell through which tasks share state (Marlow,
Newton, and Peyton Jones 2011). Once an IVar has been written to, its
value cannot change. A read waits until the cell is written to, so the
value a task reads does not depend upon the order in which the tasks
run. Kuper and Newton generalise the IVar from one write to many as the
LVar, whose writes are monotonic onto a user-specified lattice (Kuper
and Newton 2013). An LVar read can observe when its contents have
crossed a certain threshold in the lattice. Kuper and colleagues extend
this with a freeze operation, that can read the contents of the lattice
and make any future write that would change the result, an error (Kuper
et al. 2014). Distributed systems research has developed comparable
constructs for replicas that update concurrently.

Replicas of state-based Conflict-Free Replicated Data Types (CRDTs)
exchange state over a network, converging without coordination. The
state forms a join-semilattice, updates move the replica upwards within
the lattice, and a merge operation takes the least upper bound so that
replicas that have received the same updates agree, whatever the
delivery order or duplication (Shapiro et al. 2011). The CALM theorem
states this as a general principle: a program has a consistent,
coordination-free implementation if, and only if, it is expressible in
monotonic logic. Conversely, non-monotonic programs must know when all
information has arrived, as the truth of a property could change with
new information. This requires those programs to coordinate, to wait for
assurance from other nodes that all of the messages have arrived
(Hellerstein and Alvaro 2019).

Kuper and Newton join these approaches by extending the state-based CRDT
with LVar-style threshold queries (Kuper and Newton 2014). While
ordinary queries read the snapshot state of one replica, which may
differ from other replicas that have not received the same set of
messages, a threshold query waits until the replica's state has passed
some threshold in the lattice. As the state grows monotonically, once
this threshold has been passed, the answer does not change. With
eventual message delivery, every replica returns the same answer to a
threshold query. Lasp is a language that combines declarative functional
programming with CRDTs. Lasp models distributed computation in a way
that avoids unnecessary coordination (Meiklejohn and Van Roy 2015). Lasp
variables are CRDTs. A write joins data into a CRDT variable, and
operators such as map, filter and union keep an output CRDT updated as
inputs grow. A composition of CRDTs converges.

CBCL's Causal Lattice Observation Kernel (CLOK) is closest to a
state-based CRDT with threshold queries that are fed by admitted speech
acts and extended with a freeze reader. CLOK's snapshot corresponds to
an ordinary query and it also supports the threshold query. Lasp sets
aside threshold queries as the threshold cannot be written in advance
for a CRDT whose internal state is not known or whose display value is
not monotone. CLOK keeps threshold queries by restricting the program. A
dialect declares its threshold over accumulated evidence, which only
grows, and installation ensures each participant has the agreed
semantics. The freeze comes from LVish, applied in CBCL as a signed
performative within the dialect definition.

The admitted message set is joined into a lattice of evidence. A state
field selects the accepted speech acts, maps each to an element of a
lattice, joins those elements and displays the result. Snapshot,
threshold, and freeze read from this lattice. A dialect builds state
fields from a fixed set of rules that include sets, registers, counters,
a bounded-counter to represent finite resources, and a read-only context
map for the dialect and thread. Replicas that have accepted the same
messages therefore observe the same state.

\section{CBCL Design and Trust
Boundary}\label{cbcl-design-and-trust-boundary}

\par\penalty0

\subsection{Core Vocabulary and Explicit Dialect
Scopes}\label{core-vocabulary-and-explicit-dialect-scopes}

Speech act theory arose from the observation that speech acts had both
propositional content as well as illocutionary force; the underlying
intention of the speaker to assert, commit, direct, declare or express
(Searle and Vanderveken 1985). Speech acts are intended to produce an
effect on the hearer, by the hearer's understanding of the speech act.
Performatives are verbs that name the illocutionary force of a message,
such as inform, request, promise or declare. CBCL's core is a small set
of performatives for bootstrapping communication: \texttt{tell},
\texttt{ask}, \texttt{reply}, \texttt{hello}, \texttt{bye}, \texttt{ok},
\texttt{error}, \texttt{cancel}. Dialects are extensions of these core
performatives, to allow agents to express new performative messages for
domain-specific interaction protocols. Dialects and their custom
performatives are scoped within \texttt{lang} messages.

\begingroup
\small
\setlength{\LTcapwidth}{\linewidth}

\begingroup
\renewcommand{\arraystretch}{1.15}
\begin{longtable}[]{@{}
  >{\raggedright\arraybackslash}p{(\linewidth - 4\tabcolsep) * \real{0.3400}}
  >{\raggedright\arraybackslash}p{(\linewidth - 4\tabcolsep) * \real{0.2400}}
  >{\raggedright\arraybackslash}p{(\linewidth - 4\tabcolsep) * \real{0.4200}}@{}}
\caption{Requirements for an agent communication language in open,
adversarial settings.}\tabularnewline
\toprule\noalign{}
\begin{minipage}[b]{\linewidth}\raggedright
Attribution
\end{minipage} & \begin{minipage}[b]{\linewidth}\raggedright
Requirement
\end{minipage} & \begin{minipage}[b]{\linewidth}\raggedright
What it means
\end{minipage} \\
\midrule\noalign{}
\endfirsthead
\toprule\noalign{}
\begin{minipage}[b]{\linewidth}\raggedright
Attribution
\end{minipage} & \begin{minipage}[b]{\linewidth}\raggedright
Requirement
\end{minipage} & \begin{minipage}[b]{\linewidth}\raggedright
What it means
\end{minipage} \\
\midrule\noalign{}
\endhead
\bottomrule\noalign{}
\endlastfoot
\emph{The Common Business Communication Language} (McCarthy 1982, sec.
2) & Common & Express useful interactions. \\
\midrule
& Open & Communicate without prior bilateral arrangements. \\
\midrule
& Open-ended & Extend the language to express new interactions and
richer details while older message forms remain usable. \\
\midrule
& System-neutral & Agents are heterogeneous, with different software
implementations, data models and decision rules. \\
\midrule
& Transport-neutral & The same message format works across different
delivery channels. \\
\midrule
\emph{Desiderata for Agent Communication Languages} (Mayfield, Labrou,
and Finin 1995, 122--23) & Explicit semantics & Define message and
protocol meanings formally and unambiguously. \\
\midrule
& Layered communication & Distinguish the communicative act from its
domain content. \\
\midrule
& Message resilience & Handle inappropriate or malformed messages and
signal errors. \\
\midrule
\emph{CBCL: Safe Self-Extending Agent Communication} (O'Connor 2026,
secs. III--V) & Runtime language extension & Agents must be able to
define and teach new message types by exchanging CBCL messages. \\
\midrule
& Preservation of deterministic recognition & Extending the language
does not remove the limitations of the protocol grammar. \\
\midrule
& Independent verification before adoption & Each receiver must be able
to verify a proposed dialect locally and decide whether to install
it. \\
\midrule
\emph{Beyond Bitcoin: Engineering Exodus Protocols for Coordination and
Identity} (Allen 2025, 9--17) & Independence & Operate the protocol
without permission, without external dependencies. \\
\midrule
& Mathematical rules & Require verifiable evidence, such as a threshold
of signatures rather than policy. \\
\midrule
& Load-bearing constraints & Constraints are realised by the protocol
and protect against capture. \\
\midrule
& Exit & Users can exercise consent to exit through portable account
keys and records. \\
\midrule
& Offline operation & Work while disconnected and exchange the result
later. \\
\end{longtable}
\endgroup

\endgroup

\subsection{Runtime Definition, Teaching, and
Adoption}\label{runtime-definition-teaching-and-adoption}

\texttt{meta} messages are used to query, define and teach dialects. A
dialect definition describes the performative vocabulary and interaction
contract. Dialects may include performative definitions, message shapes
including custom field types, the causal protocol for message sequences,
roles, and state rules. CBCL dialect definitions are CBCL messages.
Receiving a dialect definition, the agent chooses to install the dialect
based on their local trust policy.

\subsection{Fixed Verification Invariants and Resource Bounds
(R1--R7)}\label{fixed-verification-invariants-and-resource-bounds-r1r7}

Upon installing a new dialect, CBCL first checks a set of conditions
prior to admitting the dialect. CBCL checks that the dialect is free
from direct or mutual recursion (R1), that valid resource limits are
declared for bounded expansion and evaluation (R2), that the core
performatives are not redefined (R3), that any supplied signature
verifies over the canonical representation of the dialect (R4), that
message shapes and protocols are validly defined (R5), that roles are
enactable (R6), and that state rules are correctly defined (R7). Taken
together, these checks ensure dialect extensions keep the language in
the class of DCFL.

\subsection{Content-Addressed Protocols, Authentication, and Thread
Roles}\label{content-addressed-protocols-authentication-and-thread-roles}

A CBCL message, such as a dialect definition, is referred to by its
self-address, the hash of its canonicalised S-expression form. This
self-address allows for participants to refer to a particular dialect
without relying on any naming authority. A separate author-chosen name
may be used as a pointer. Authentication links an agent to a persistent
cryptographic identity, such as a Decentralised Identifier (DID), which
they use to sign dialects and messages. CBCL records messages in a
causal history as a Merkle directed acyclic graph (Merkle DAG), local to
each participant. A thread \texttt{cast} assigns specific cryptographic
keys to the roles declared by the protocol. The root message in a thread
commits to the sealed group of participants and their role assignment.
The nominated cast assents by participating in their assigned roles,
signing messages in the course of the interaction.

\subsection{Adversarial Behaviour and Host
Enforcement}\label{adversarial-behaviour-and-host-enforcement}

Studying the growth and success of the World Wide Web, Kleinberg et
al.~propose a node-copying model of network formation, whereby new pages
acquire links to related pages by copying the links of existing pages
(J. M. Kleinberg et al. 1999). This copy mechanism depends on
participants being able to inspect the existing pages and their links.
The Web's open architecture thus supported both the reuse of existing
connections and the publication of new pages without prior approval from
a central authority. This open architecture also permits participants to
publish content and links designed to manipulate others.

We must assume that an open network will be an adversarial environment.
Agents may encounter maliciously crafted inputs from other, untrusted
agents. Therefore, incoming messages must pass structural recognition,
authentication, role verification, and causal admission checks before
contributing to the admitted message set and state observations.
Conformance to the interaction protocol of a dialect does not establish
that the effectful action requested is safe or authorised. The
application of state observations to external effects remains a separate
host enforcement obligation, where local policy must determine which
actions may execute.

\section{Causal Verification and Distributed
Accountability}\label{causal-verification-and-distributed-accountability}

\par\penalty0

\subsection{The Interaction Model as Sets and
Functions}\label{the-interaction-model-as-sets-and-functions}

The design of the CBCL can be viewed as a model over sets and functions.
Given an alphabet \(\Sigma\), an installed environment \(E\) with
recognised language \(L_E \subseteq \Sigma^*\), a thread \(t\), and the
dialect \(D\) in scope with its causal protocol \(P\). For a recognised
input \(x\in L_E\), let \(c(x)\in L_E\) be its canonical encoding. We
identify each act with its canonical encoding when addressing it or
comparing records.

\begingroup
\renewcommand{\arraystretch}{1.15}
\begin{longtable}[]{@{}
  >{\raggedright\arraybackslash}p{(\linewidth - 4\tabcolsep) * \real{0.1400}}
  >{\raggedright\arraybackslash}p{(\linewidth - 4\tabcolsep) * \real{0.3400}}
  >{\raggedright\arraybackslash}p{(\linewidth - 4\tabcolsep) * \real{0.5200}}@{}}
\toprule\noalign{}
\begin{minipage}[b]{\linewidth}\raggedright
Map
\end{minipage} & \begin{minipage}[b]{\linewidth}\raggedright
Type
\end{minipage} & \begin{minipage}[b]{\linewidth}\raggedright
Meaning
\end{minipage} \\
\midrule\noalign{}
\endhead
\bottomrule\noalign{}
\endlastfoot
\(h\) & \(L_E \to H\) & Content address of an act \\
\midrule
\(\mathit{from}\) & \(L_E \to K\) & Key the act claims as its signer \\
\midrule
\(\mathit{role}\) & \(L_E \to \mathit{Role}\) & Role the act is sent
in \\
\midrule
\(\mathit{cites}\) & \(L_E \to \mathcal{P}(H)\) & Addresses of the
predecessors the act cites \\
\midrule
\(\mathit{auth}\) & \(L_E \to \{0,1\}\) & Host predicate: the key
\(\mathit{from}(m)\) signed the attestation of \(h(m)\) \\
\midrule
\(\mathit{cast}_t\) & \(\mathit{Role} \to \mathcal{P}(K)\) & Keys
assigned to each role, fixed at the root of thread \(t\) \\
\midrule
\(\mathit{verify}\) &
\(L_E \times \{P\} \times \mathcal{P}(L_E) \to \mathit{Verdict}\) &
Causal verdict on an act against a set of acts \\
\midrule
\(f_D\) & \(\mathcal{P}_{\mathrm{fin}}(L_E) \to \mathit{State}\) & State
rules of the dialect \\
\end{longtable}
\endgroup

Where
\(\mathit{Verdict} = \{\mathit{Violation}, \mathit{Unknown}, \mathit{Valid}\}\),
and \(h(X) = \{h(m) : m \in X\}\) for a set of acts \(X\).

\textbf{Definition (Admission).} Let \(S \subseteq L_E\) be a finite set
of records. The admission operator
\(\Phi_S : \mathcal{P}(S) \to \mathcal{P}(S)\) takes a set \(X\) of acts
already accepted and returns the records that pass four checks against
it:

\[
\Phi_S(X) = \left\{\, m \in S \;\middle|\;
\begin{array}{ll}
\mathit{auth}(m) = 1 & \text{the act is authenticated} \\
\mathit{from}(m) \in \mathit{cast}_t(\mathit{role}(m)) & \text{its signer holds its role} \\
\mathit{cites}(m) \subseteq h(X) & \text{its predecessors are accepted} \\
\mathit{verify}(m, P, X) = \mathit{Valid} & \text{it is causally valid}
\end{array}
\right\}.
\]

The Knaster--Tarski theorem gives a least fixed point (Tarski 1955,
theorem 1), which we take as the accepted history. CLOK then applies the
dialect's state rules to this accepted set:

\[ 
A(S) = \mathrm{lfp}\,\Phi_S,
\qquad
\sigma(S) = f_D(A(S)).
\]

\textbf{Definition (Participant view).} A participant \(i\) that has
received inputs \(x_1, \ldots, x_n \in \Sigma^*\) holds the record set
\(S_i\). Its state after admission reaches the fixed point is
\(\sigma_i\):

\[
S_i = \{\, c(x_k) : 1 \le k \le n,\; x_k \in L_E,\; \mathit{auth}(x_k)=1 \,\},
\qquad
\sigma_i = \sigma(S_i).
\]

The participant checks each incoming message against \(L_E\). Messages
that fail recognition are rejected. Recognised messages that pass
authentication are added to its record set \(S_i\). Records are never
removed, so \(S_i\) is a grow-only set.

Thus, we distinguish four nested sets of messages:

\[
\underbrace{\Sigma^*}_{\text{inputs}}
\;\supseteq\;
\underbrace{L_E}_{\text{recognised acts}}
\;\supseteq\;
\underbrace{S_i}_{\text{held records}}
\;\supseteq\;
\underbrace{A(S_i)}_{\text{accepted acts}}.
\]

The first set inclusion function bounds the behaviour of the recogniser.
Without this constraint, safely accepting inputs and producing identical
interpretations across endpoints is not achievable (Sassaman, Patterson,
Bratus, Locasto, et al. 2011). With this bounded recogniser, each
subsequent step terminates with a verdict as a total computable function
of the recognised act. Recognition is a total computable function
\(r_E:\Sigma^*\to\{0,1\}\), defined by:

\[
r_E(x)=1 \iff x\in L_E.
\]

The interaction model separates assumptions about cryptographic services
from the properties established by CBCL's message admission rules. Two
assumptions concern the correctness and unforgeability of cryptographic
signatures and the collision and preimage resistance of hash functions
used for content-addressing messages. Three properties concern message
recognition, persistence of verdicts as more evidence arrives, and the
correctness of state interpretation.

\textbf{Assumptions:}

\begin{itemize}
\tightlist
\item
  \textbf{A1 (addresses).} A content-address names one message. Within
  the histories under consideration, equal addresses identify equal
  canonical acts.
\item
  \textbf{A2 (authentication).} A verified signature check is evidence
  that the key holder signed the message. A signature cannot be forged.
  Formally, \(\mathit{auth}\) is sound: \(\mathit{auth}(m) = 1\) only if
  the holder of the key \(\mathit{from}(m)\) signed the attestation of
  \(h(m)\).
\end{itemize}

\textbf{Properties:}

\begin{itemize}
\tightlist
\item
  \textbf{P1 (recognition).} Every input is accepted or rejected in
  finite time, after being read in full. Formally, membership in \(L_E\)
  is decided by a deterministic pushdown recogniser that consumes the
  whole input.
\item
  \textbf{P2 (verdicts).} Verdicts are logically monotone. Additional
  evidence cannot revert a terminal verdict. Formally,
  \(\mathit{verify}\) is monotone in the knowledge order
  \(\sqsubseteq\), in which \(\mathit{Unknown}\) lies below the two
  incomparable terminal verdicts, \(\mathit{Valid}\) or
  \(\mathit{Violation}\):
  \[S \subseteq S' \;\Longrightarrow\; \mathit{verify}(m,P,S) \sqsubseteq \mathit{verify}(m,P,S').\]
  The verdicts over two replicas then both lie below the verdict over
  their union, and two terminal verdicts for one act over compatible
  stores coincide.
\item
  \textbf{P3 (state).} State depends on the set of accepted acts not on
  their order or duplication. Formally, \(f_D\) depends on its argument
  only as a set, and is monotone from inclusion into a state lattice of
  evidence summaries. The values an application reads are projections of
  that lattice, and a projection may decrease.
\end{itemize}

\textbf{Consequences:}

A replica stores records, but may not admit all of those records into
the accepted set. An act may depend on a predecessor that has not yet
arrived. Admission checks each act's role, accepted predecessors and
causal verdict.

For a finite store \(S\), starting with no accepted acts, repeatedly
apply \(\Phi_S\). Given A1, A2 and P2, this operation is monotone.
Enlarging the accepted set cannot invalidate an earlier acceptance. Each
strict increase adds at least one act from \(S\), so there can be at
most \(|S|\) such increases. Iteration ends at the least fixed point,
\(A(S)\), where applying the admission rules adds no further acts.

A replica may accept acts in any order. Accepting one act does not
invalidate the admission conditions of other acts. If every eligible act
is eventually accepted, the replica reaches \(A(S)\) for the finite
store. Once admitted, acts are never retracted from the accepted set.

Fix a dialect and a common finite valid history \(H\) for a thread.
Suppose each replica receives exactly the acts of \(H\) in that thread
and retains pending acts. Each act has finitely many lower-ranked
prerequisites in \(H\) and stays enabled once they are accepted. If each
replica eventually admits every continuously enabled act, all reach
\(H\) and give the same state observations.

\textbf{Environment and proof boundary:}

These consequences hold for a fixed environment and defined domain of
messages, such as messages in a thread. Dialect installation under the
conditions R1--R7 preserves deterministic context-free recognition. A
message from an unknown dialect may be retained or received after
installation for the eventual delivery to apply.

Verdict stability, DCFL preservation after a finite expansion of
dialects, and state and replica results over typed models are mechanised
in Lean, which are elaborated in \hyperref[proof-boundaries]{Mechanised
Models and Proof Boundaries}.

\begin{figure}
\centering
\includegraphics[width=\linewidth,height=8in,keepaspectratio,alt={The stratified admission pipeline.}]{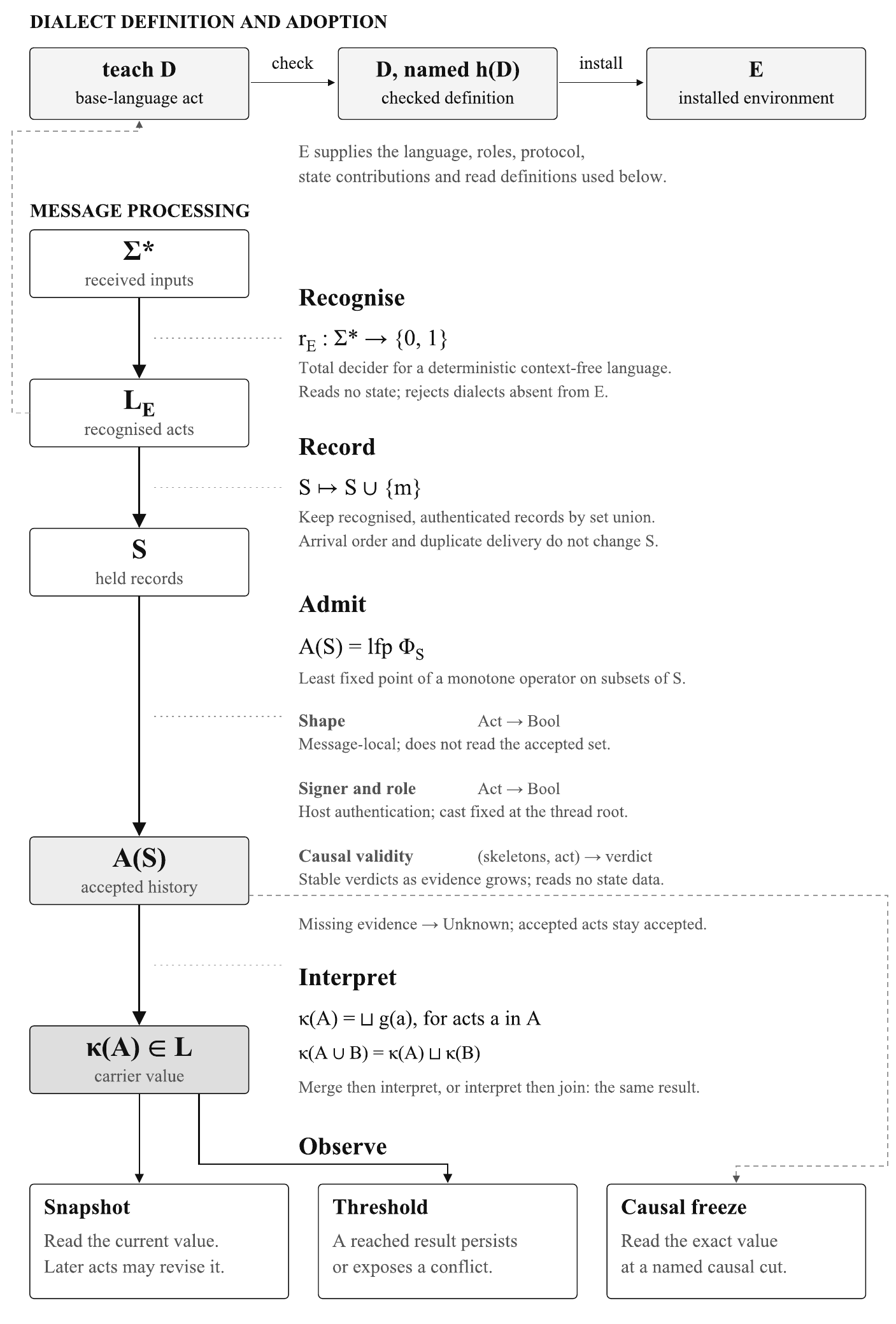}
\caption{The stratified admission
pipeline.}\label{fig:stratified-pipeline}
\end{figure}

\subsection{Recognition Under
Extension}\label{recognition-under-extension}

After a finite sequence of installations, a deterministic pushdown
recogniser decides membership in \(L_E\). In a scoped message the
\texttt{lang} token and the unique installed dialect name select the
subgrammar. The Rust parser is checked against reference vectors, and
fuzz tests exercise the round trip from parsing through serialisation
and back to parsing. Equivalence between the implementation and the Lean
recogniser remains an open proof obligation.

\subsection{Admission Under Partial
Information}\label{admission-under-partial-information}

Compound obligations require a rule for combining unresolved checks.
CBCL uses the truth order
\texttt{Violation\ \textless{}\ Unknown\ \textless{}\ Valid}. Fan-in
messages take the minimum from the meet, while alternatives take the
maximum from the join. This is the strong Kleene logic for conjunction
and disjunction (Kleene 1952).

Information order describes how a verdict is resolved as evidence
arrives. \texttt{Unknown} can resolve to the terminal verdict of either
\texttt{Valid} or \texttt{Violation}. A withheld predecessor may leave
an obligation indefinitely unresolved. A timeout is not a protocol
violation, but rather a host policy decision. \texttt{Unknown}
represents the pending state of a partial computation.

\subsection{Causal Locality and Conditional Local-to-Global
Verification}\label{causal-locality-and-conditional-local-to-global-verification}

Endpoint projection derives local obligations for sending and receiving
messages for the shared dialect. Under causal locality, each agent
performing a role in the dialect has access to the evidence required to
enact its obligations in that role. This does not guarantee that agents
will produce the messages that complete the enactment of the agreed
protocol. We prove that safe, causally closed histories project to safe
role views and that compatible, safe, closed views reconstruct a safe
history. An obligation is eventually fulfilled if it has a finite tree
of valid prerequisites that participants undertake to produce and
continuously enabled work is performed fairly.

\subsection{Selective Disclosure and Evidence
Delivery}\label{selective-disclosure-and-evidence-delivery}

An endpoint may only require the message type without the full message
payload in order to determine which branch in the protocol the
predecessor has chosen. A shared dialect can declare that it derives
causal locality, causing each endpoint to construct message envelopes
that withhold the message payload, in order to limit disclosure.

\subsection{Attributable Violations and Equivocation
Detection}\label{attributable-violations-and-equivocation-detection}

Suppose a dialect makes \texttt{offer} and \texttt{refuse} exclusive
alternatives for Alice in one thread. Each message can pass admission on
its own. If Alice signs both, a recipient who sees only the offer has
insufficient evidence of equivocation. A verifier who receives the pair
checks both signatures under Alice's key, the thread identifier and the
choice declared by the pinned dialect. It can forward the signed pair so
another verifier can repeat the check without access to its message
store. Later messages cannot undo this evidence. Every verifier that
eventually receives and checks the pair under the same dialect and
authentication assumptions identifies the same key.

When both alternatives specify the same sending role, the Lean theorem
attributes the conflict to that role and the Rust verifier identifies
the key that signed both acts. \footnote{Correspondence between the
  \href{https://git.anuna.io/anuna-research/cbcl-rs/src/commit/90aa20f78868bf5cf3ef42534a998cf6d12661b7/lean-cbcl/LeanCbcl/ConflictAttribution.lean\#L110}{Lean
  model} and the
  \href{https://git.anuna.io/anuna-research/cbcl-rs/src/commit/90aa20f78868bf5cf3ef42534a998cf6d12661b7/crates/cbcl-core/src/equivocation.rs\#L593}{Rust
  conflict check} remains unproved.}

\section{State and Execution over Accepted
Acts}\label{state-and-execution-over-accepted-acts}

\par\penalty0

\subsection{Causal Lattice Observation
Kernel}\label{causal-lattice-observation-kernel}

Which observations remain justified as more evidence arrives? The Causal
Lattice Observation Kernel (CLOK) separates how the set of accepted
messages accumulates from how the evidence is read, refining the
interpretation of accepted acts and leaves the conditions for admission
unchanged.

A dialect can declare three kinds of read, subject to field eligibility:

\begingroup
\renewcommand{\arraystretch}{1.15}
\begin{longtable}[]{@{}
  >{\raggedright\arraybackslash}p{(\linewidth - 4\tabcolsep) * \real{0.1400}}
  >{\raggedright\arraybackslash}p{(\linewidth - 4\tabcolsep) * \real{0.4000}}
  >{\raggedright\arraybackslash}p{(\linewidth - 4\tabcolsep) * \real{0.4600}}@{}}
\toprule\noalign{}
\begin{minipage}[b]{\linewidth}\raggedright
Read
\end{minipage} & \begin{minipage}[b]{\linewidth}\raggedright
What it reports
\end{minipage} & \begin{minipage}[b]{\linewidth}\raggedright
What later accepted evidence can do
\end{minipage} \\
\midrule\noalign{}
\endhead
\bottomrule\noalign{}
\endlastfoot
Snapshot & The value shown by the history currently visible & Revise
it \\
\midrule
Threshold & A stable successful fact, such as two approvals having
arrived & Leave it in place or expose a conflict. It cannot select a
different successful answer or return the read to pending \\
\midrule
Freeze & The exact value at a causal cut named by a signed act & Leave
the value unchanged. Contributions outside the cut are recorded as
superseded, or fault \\
\end{longtable}
\endgroup

\textbf{Accumulation:} For a field \(F\), each accepted act \(a\)
contributes an element \(g_F(a)\) of a carrier lattice. The carrier
value \(\kappa_F(A)\) of a history \(A\) is the join of its
contributions, and a display map \(p_F\) turns that value into an
observation that the application reads:

\[
\kappa_F(A)=\bigsqcup_{a\in A} g_F(a),
\qquad
\operatorname{snap}_F(A)=p_F(\kappa_F(A)).
\]

The design adapts the LVars model of Kuper and Newton and its LVish
extension with freezing (Kuper and Newton 2013; Kuper et al. 2014).

\textbf{Notation.} Let \(D\) be a successfully installed dialect, with
an authenticated cast and immutable message interpretation. Let
\((\mathcal A,\preceq)\) be its accepted acts ordered by reflexive
causal ancestry, generated by \texttt{:caused-by} citations. Histories
\(A,B\in\mathrm{Hist}\) are finite, predecessor-closed subsets of
\(\mathcal A\); their union is a history. The state kernel interprets
histories but does not decide admission.

The causal cuts of a finite accepted history form a distributive lattice
under union and intersection (Birkhoff 1935), and the kernel maps the
union of two cuts to the join of their accumulated states.

\textbf{Definition (Causal Lattice Observation Kernel).} Let \(D\) have
state fields \(F_1,\ldots,F_n\) in clause order. Its Causal Lattice
Observation Kernel is the tuple

\[
\mathrm{CLOK}_D=\bigl(\,(\mathcal A,\preceq),\;(L_F,g_F,p_F)_{F\in\{F_1,\ldots,F_n\}},\;\mathcal Q,\;\mathcal Z\,\bigr).
\]

\begingroup
\renewcommand{\arraystretch}{1.15}
\begin{longtable}[]{@{}
  >{\raggedright\arraybackslash}p{(\linewidth - 4\tabcolsep) * \real{0.2000}}
  >{\raggedright\arraybackslash}p{(\linewidth - 4\tabcolsep) * \real{0.4400}}
  >{\raggedright\arraybackslash}p{(\linewidth - 4\tabcolsep) * \real{0.3600}}@{}}
\toprule\noalign{}
\begin{minipage}[b]{\linewidth}\raggedright
Component
\end{minipage} & \begin{minipage}[b]{\linewidth}\raggedright
Content
\end{minipage} & \begin{minipage}[b]{\linewidth}\raggedright
Supplied by
\end{minipage} \\
\midrule\noalign{}
\endhead
\bottomrule\noalign{}
\endlastfoot
\((\mathcal A,\preceq)\) & Accepted acts under causal ancestry: the
accepted Merkle DAG & Admission \\
\midrule
\((L_F,g_F,p_F)\) & For each field, a carrier, a contribution map and a
display map & The field's state rule \\
\midrule
\(\mathcal Q\) & Threshold declarations: named queries \((F,Q)\) and
compound conditions & The state clause \\
\midrule
\(\mathcal Z\) & Freeze declarations: at most one per field, giving a
freezing verb and a policy, \texttt{supersede} or \texttt{fault} & The
state clause \\
\end{longtable}
\endgroup

The kernel interprets an accepted message history in two stages.

\begin{enumerate}
\def\labelenumi{\arabic{enumi}.}
\tightlist
\item
  \emph{Lattice interpretation.} The store is the product lattice
  \(L_D=\prod_F L_F\). The interpretation
  \(\kappa_D:\mathrm{Hist}\to L_D\) joins the contributions of the acts
  of a history, field by field, and preserves joins:
  \[\kappa_D(A)=\bigl(\kappa_{F_1}(A),\ldots,\kappa_{F_n}(A)\bigr),\qquad \kappa_D(A\cup B)=\kappa_D(A)\sqcup\kappa_D(B).\]
\item
  \emph{Read interface.} Three kinds of read take observations from the
  store. They differ in what further accepted evidence can do to a
  result already returned.
\end{enumerate}

\begingroup
\renewcommand{\arraystretch}{1.15}
\begin{longtable}[]{@{}
  >{\raggedright\arraybackslash}p{(\linewidth - 4\tabcolsep) * \real{0.1600}}
  >{\raggedright\arraybackslash}p{(\linewidth - 4\tabcolsep) * \real{0.4000}}
  >{\raggedright\arraybackslash}p{(\linewidth - 4\tabcolsep) * \real{0.4400}}@{}}
\toprule\noalign{}
\begin{minipage}[b]{\linewidth}\raggedright
Read
\end{minipage} & \begin{minipage}[b]{\linewidth}\raggedright
Result on a history \(A\)
\end{minipage} & \begin{minipage}[b]{\linewidth}\raggedright
When the history grows to \(B\supseteq A\)
\end{minipage} \\
\midrule\noalign{}
\endhead
\bottomrule\noalign{}
\endlastfoot
Snapshot & \(\operatorname{snap}_F(A)=p_F(\kappa_F(A))\) & The value may
be revised \\
\midrule
Threshold & \(\operatorname{read}_{F,Q}(A)\): reached, pending or fault
& A reached alternative persists or the read faults \\
\midrule
Freeze & \(\operatorname{frozen}_F(A,f)=\operatorname{snap}_F(C_f)\) for
the cut \(C_f=\{a:a\preceq f\}\) of the earliest freezer \(f\) & The
value is unchanged; contributions outside the cut are superseded or
fault \\
\end{longtable}
\endgroup

\begin{figure}
\centering
\includegraphics[width=1\linewidth,height=\textheight,keepaspectratio,alt={Two approvals contribute to the live threshold. A separately declared frozen field counts only the approval in the causal past of the close act.}]{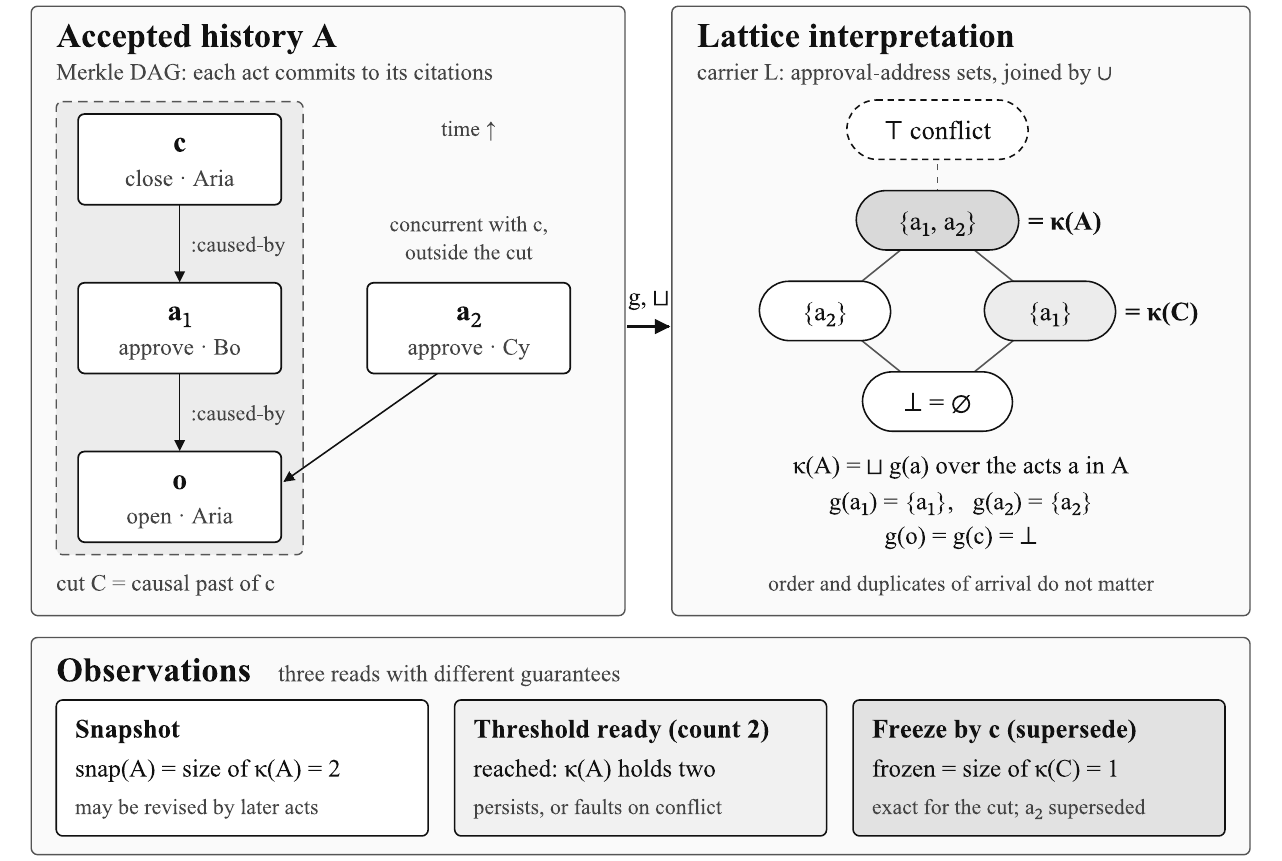}
\caption{Two approvals contribute to the live threshold. A separately
declared frozen field counts only the approval in the causal past of the
close act.}\label{fig:clok-lattice-interpretation}
\end{figure}

The complete observation \(\operatorname{obs}_D(A)\) is the vector of
all named outputs in clause order. A display may consult earlier fields,
which is why the fields are ordered. The kernel holds no state of its
own: it is determined by the installed dialect, and every observation is
a function of the accepted set of messages, so equal sets give equal
observations. In the interaction model, \(f_D\) is the interpretation
\(\kappa_D\) and the values an application reads are components of
\(\operatorname{obs}_D\). The definitions that follow specify each
component, and Figure \ref{fig:clok-lattice-interpretation} traces the
constructed history.

\textbf{Definition (Field interpretation).} Each source field \(F\) is
interpreted by three components.

\begingroup
\renewcommand{\arraystretch}{1.15}
\begin{longtable}[]{@{}
  >{\raggedright\arraybackslash}p{(\linewidth - 4\tabcolsep) * \real{0.2200}}
  >{\raggedright\arraybackslash}p{(\linewidth - 4\tabcolsep) * \real{0.3800}}
  >{\raggedright\arraybackslash}p{(\linewidth - 4\tabcolsep) * \real{0.4000}}@{}}
\toprule\noalign{}
\begin{minipage}[b]{\linewidth}\raggedright
Component
\end{minipage} & \begin{minipage}[b]{\linewidth}\raggedright
Type
\end{minipage} & \begin{minipage}[b]{\linewidth}\raggedright
Purpose
\end{minipage} \\
\midrule\noalign{}
\endhead
\bottomrule\noalign{}
\endlastfoot
Carrier \(L_F\) & Join-semilattice \((L_F, \sqcup_F, \bot_F)\) &
Accumulated evidence \\
\midrule
Contribution \(g_F\) & \(\mathcal A \to L_F\) & What one accepted act
adds \\
\midrule
Display \(p_F\) & \(L_F \to V_F\) & The application value shown \\
\end{longtable}
\endgroup

The kernel combines each act's contribution into accumulated evidence
\(\kappa_F(A)\), then applies the display map to obtain a snapshot:

\[
\kappa_F(A)=\bigsqcup_{a\in A}g_F(a),
\qquad
\operatorname{snap}_F(A)=p_F(\kappa_F(A)).
\]

An empty history does not contribute any evidence:
\(\kappa_F(\varnothing)=\bot_F\). Join is associative, commutative and
idempotent. Two histories can be combined by joining their evidence:

\[
\kappa_F(A\cup B)=\kappa_F(A)\sqcup_F\kappa_F(B).
\]

Write \(x\sqsubseteq_F y\) when \(y\) contains at least as much evidence
as \(x\), meaning \(x\sqcup_F y=y\). Adding acts can only increase the
accumulated evidence:

\[
A\subseteq B \;\Longrightarrow\; \kappa_F(A)\sqsubseteq_F\kappa_F(B).
\]

\textbf{Definition (Observation).} A named observation returns a value,
remains pending where permitted, or reports a fault supported by a
finite set of act addresses. The value may be a snapshot, a reached
threshold alternative or a frozen value. In the following definitions,
\(\operatorname{Reached}(q)\) denotes a threshold read returning
alternative \(q\).

\textbf{Definition (Threshold read).} An eligible source field \(F\) has
a greatest element \(\top_F\) denoting conflict. An installed query
supplies a nonempty set of alternatives
\(Q\subseteq L_F\setminus\{\top_F\}\) that are pairwise incompatible:

\[
q\sqcup_F r=\top_F
\quad\text{for all distinct } q,r\in Q.
\]

Its read over a history \(A\) is the first case that applies, where
\(E\) is the finite set of act addresses witnessing a fault:

\[
\operatorname{read}_{F,Q}(A)=
\begin{cases}
\operatorname{Fault}(E) & \text{if } \kappa_F(A)=\top_F \text{ or the source or a dependency faults},\\
\operatorname{Reached}(q) & \text{if } q\in Q \text{ and } q\sqsubseteq_F\kappa_F(A),\\
\operatorname{Pending} & \text{otherwise}.
\end{cases}
\]

A threshold is only valid if it can't be undone by new information and
competing outcomes are not both considered true.

\textbf{Definition (Compound condition).} Conditions are built from
threshold reads by conjunction:

\[
c \;::=\; \operatorname{read}(F,q) \;\mid\; \operatorname{and}(c_1,\ldots,c_n),
\qquad n\geq 2.
\]

A leaf \(\operatorname{read}(F,q)\) reads element \(q\) of an eligible
earlier source field \(F\). If the children of a conjunction have
results \(r_1,\ldots,r_n\), and
\(I=\{\,i : r_i=\operatorname{Fault}(E_i)\,\}\) indexes the faulting
children, the conjunction returns the first case that applies:

\[
\operatorname{and}(r_1,\ldots,r_n)=
\begin{cases}
\operatorname{Fault}\bigl(\bigcup_{i\in I}E_i\bigr) & \text{if } I\ne\varnothing,\\
\operatorname{Reached}(\mathrm{true}) & \text{if every child is reached},\\
\operatorname{Pending} & \text{otherwise}.
\end{cases}
\]

Each leaf keeps its own source scope.

\textbf{Definition (Causal freeze).} Let \(\preceq\) be reflexive causal
ancestry. For a unique earliest authorised freezer \(f\), the frozen cut
and the frozen value are

\[
C_f=\{\,a : a\preceq f\,\},
\qquad
\operatorname{frozen}_F(A,f)=\operatorname{snap}_F(C_f),
\]

A valid freeze fixes the value at the earliest available cut, with
concurrent earliest freezes causing a fault. Contributions outside the
cut are superseded or faulted, and supersede-frozen sources cannot
support threshold reads.

\textbf{Proposition (Agreement and persistence).} Let \(F\) be an
eligible source with query \(Q\), under the installed source and
conflict laws.

\begin{enumerate}
\def\labelenumi{\arabic{enumi}.}
\tightlist
\item
  \emph{Persistence.} If \(A\subseteq B\) and
  \(\operatorname{read}_{F,Q}(A)=\operatorname{Reached}(q)\), then
  \(\operatorname{read}_{F,Q}(B)\) is \(\operatorname{Reached}(q)\) or a
  fault.
\item
  \emph{Agreement.} If
  \(\operatorname{read}_{F,Q}(A)=\operatorname{Reached}(q)\) and
  \(\operatorname{read}_{F,Q}(B)=\operatorname{Reached}(r)\), then
  \(q=r\) or the joint evidence of \(A\) and \(B\) exposes conflict.
\end{enumerate}

For the simple carrier case, agreement follows from incompatibility and
the merge law. Since \(q\sqsubseteq_F\kappa_F(A)\) and
\(r\sqsubseteq_F\kappa_F(B)\),

\[
q\ne r
\;\Longrightarrow\;
q\sqcup_F r=\top_F
\;\Longrightarrow\;
\kappa_F(A\cup B)=\kappa_F(A)\sqcup_F\kappa_F(B)=\top_F.
\]

Equal accepted sets interpret the same observations, frozen values agree
only with the same freezer, and fault evidence supports replay. These
results do not guarantee arbitrary program behaviour, eventual agreement
or the finality of external effects.

\textbf{Definition (Bounded counter).} A bounded counter keeps a shared
integer above a floor \(\ell\) by allocating exclusive decrement rights
to accounts (Balegas et al. 2015). The opener fixes the accounts \(K\)
and their initial rights \(r(k)\in\mathbb N\). Its value is

\[
v=\ell+\sum_{k\in K} r(k).
\]

Each operation specifies a positive integer \(n\). Its source account
\(k\) is the authenticated signer, never a caller-supplied field.

\begingroup
\renewcommand{\arraystretch}{1.15}
\begin{longtable}[]{@{}
  >{\raggedright\arraybackslash}p{(\linewidth - 6\tabcolsep) * \real{0.1600}}
  >{\raggedright\arraybackslash}p{(\linewidth - 6\tabcolsep) * \real{0.2800}}
  >{\raggedright\arraybackslash}p{(\linewidth - 6\tabcolsep) * \real{0.3400}}
  >{\raggedright\arraybackslash}p{(\linewidth - 6\tabcolsep) * \real{0.2200}}@{}}
\toprule\noalign{}
\begin{minipage}[b]{\linewidth}\raggedright
Operation
\end{minipage} & \begin{minipage}[b]{\linewidth}\raggedright
Requires
\end{minipage} & \begin{minipage}[b]{\linewidth}\raggedright
Rights
\end{minipage} & \begin{minipage}[b]{\linewidth}\raggedright
Value
\end{minipage} \\
\midrule\noalign{}
\endhead
\bottomrule\noalign{}
\endlastfoot
Increment & \(k\) has the issuer role & \(r(k)\) gains \(n\) &
\(v+n\) \\
\midrule
Decrement & \(r(k)\geq n\) & \(r(k)\) loses \(n\) & \(v-n\) \\
\midrule
Transfer to \(j\) & \(r(k)\geq n\) & Move \(n\) from \(r(k)\) to
\(r(j)\) & unchanged \\
\end{longtable}
\endgroup

Rights remain nonnegative, ensuring \(v\geq\ell\). Accounts act
concurrently within their allocations; an account short of rights needs
a transfer. An optional ceiling uses a second budget for increment
headroom.

The kernel interprets the rule as follows.

\begin{itemize}
\tightlist
\item
  \emph{Carrier.} The full accepted history: finite act sets under
  union, with \(g_F(a)=\{a\}\). No smaller summary is available.
\item
  \emph{Read.} A resource read checks initial rights, issuance
  authority, and coverage of each decrement or transfer by rights in its
  resource past. Resource citations are recorded separately from causal
  citations.
\item
  \emph{Result.} One of the following; Pending and Fault expose no
  spendable balance.
\end{itemize}

\begingroup
\renewcommand{\arraystretch}{1.15}
\begin{longtable}[]{@{}
  >{\raggedright\arraybackslash}p{(\linewidth - 4\tabcolsep) * \real{0.1600}}
  >{\raggedright\arraybackslash}p{(\linewidth - 4\tabcolsep) * \real{0.4200}}
  >{\raggedright\arraybackslash}p{(\linewidth - 4\tabcolsep) * \real{0.4200}}@{}}
\toprule\noalign{}
\begin{minipage}[b]{\linewidth}\raggedright
Result
\end{minipage} & \begin{minipage}[b]{\linewidth}\raggedright
When
\end{minipage} & \begin{minipage}[b]{\linewidth}\raggedright
Carries
\end{minipage} \\
\midrule\noalign{}
\endhead
\bottomrule\noalign{}
\endlastfoot
Ready & All resource dependencies are present and all operations are
covered & The value and each account's rights \\
\midrule
Pending & A resource dependency is missing & Missing addresses \\
\midrule
Fault & The history is invalid or an account issues competing operations
from the same resource state & A reason and supporting acts \\
\end{longtable}
\endgroup

\begin{itemize}
\tightlist
\item
  \emph{Read class.} A ready balance can decrease as the history grows,
  so resource validation is not an ordinary count threshold.
\item
  \emph{Finality.} The lattice neither certifies spends nor reverses
  external effects. The default profile uses a durable host gate to
  serialise each account's operations; \texttt{quorum-budget} assumes
  \(3f+1\) validators, at most \(f\) Byzantine (hence at least \(2f+1\)
  honest), and requires certificates of \(2f+1\) authenticated votes
  before effects.
\end{itemize}

\subsection{Deterministic State Rules and Replica
Agreement}\label{deterministic-state-rules-and-replica-agreement}

CBCL replicas exchange speech acts and deterministically interpret state
from the set of accepted acts. Dialects express rules for state
interpretation. State rules are limited to selections and reductions.
Selections filter acts by verb, role, signer, or causal position within
the protocol. Reductions compute registers, sets, counts, or totals.
Some state rules require participants to supply a hybrid logical
timestamp (Kulkarni et al. 2014) for last write wins (LWW) semantics.
The bounded-counter rule protects a non-monotone invariant by allocating
participants the rights to a finite resource, without global ordering.
Participants order transactions within their allocation locally, with
causal ordering between participants. Following Stingray, validators
vote on proposed transfers. An honest validator only signs off on
proposed transfers if the transfer amount is within the sender's
allocated budget. Validators coordinate through quorum signatures, but
can certify transfers without requiring a global transaction order
(Sridhar, Sonnino, and Kokoris-Kogias 2025).

\subsection{Supersession, Concurrent Writes, and Domain
Filtering}\label{supersession-concurrent-writes-and-domain-filtering}

A last-write-wins (LWW) field uses the hybrid logical clock timestamps
(HLCs) supplied by the senders. In \texttt{lww-per-signer}, only the
same signer can supersede its own writes. For each key, \texttt{lww-map}
selects the greatest surviving write in lexicographic order of physical
time, logical counter, signer, and content address. An update uses
\texttt{:replaces} to name the write it supersedes, with
\texttt{:caused-by} naming the causal predecessor the update references.
A multi-value map displays the distinct surviving values for a key. The
LWW map displays the value of the winning write.

\subsection{Deterministic Intent
Binding}\label{deterministic-intent-binding}

\texttt{intend} prepares a valid speech act, which the host then signs
with the agent's private key. This separation of concerns provided by
the common speech-act format and admission rules serves as the spanning
layer of Beck's hourglass model, with minimal sufficiency as the design
goal (Beck 2019). Applications above CBCL request an action with just a
performative and its data, whilst hosts below it choose how to store and
use keys and deliver messages. The intent binder checks who may speak,
resolves recipient keys, and supplies references to causal predecessor
messages so that each client can use the same rules.

\subsection{Execution Refinement and External
Effects}\label{execution-refinement-and-external-effects}

\begin{figure}
\centering
\includegraphics[width=1\linewidth,height=\textheight,keepaspectratio,alt={Only acceptance increments the counter.}]{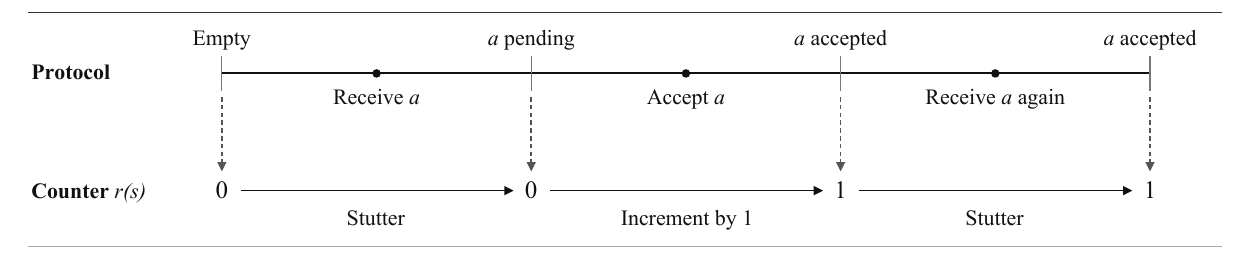}
\caption{Only acceptance increments the
counter.}\label{fig:counter-stuttering}
\end{figure}

A duplicate message to increment a counter should only apply the
increment once. In \emph{The Existence of Refinement Mappings}, Abadi
and Lamport show how to prove that a lower-level specification correctly
implements a higher-level one. Each concrete protocol step has a
corresponding abstract step. In CBCL, the mapping \(r(s)=f_D(A_s)\)
gives the abstract state for a concrete state \(s\) by applying the
rules of dialect \(D\) to its accepted acts \(A_s\). A duplicate message
delivery leaves \(A_s\) unchanged, and thus, also leaves the state of
the counter unchanged. This is the \emph{stuttering step} of Lamport's
temporal logic, which allows the CBCL protocol extra steps as it refines
the specification for the abstract state machine (Lamport 1994). Figure
\ref{fig:counter-stuttering} follows one increment through three
protocol steps.

The Lean \emph{refinement} proof relates each execution step to an
independently specified application. The empty history must give a
permitted starting state. Each newly accepted act must satisfy its
specified transition rule, even if the value stays the same. A run can
satisfy these rules while waiting forever. A valid act is eventually
accepted if the agent's replica retains the pending message and all of
the prerequisite messages, and eventually processes every act (Anuna
Research 2026). \footnote{The Lean source gives the
  \href{https://git.anuna.io/anuna-research/cbcl-rs/src/commit/90aa20f78868bf5cf3ef42534a998cf6d12661b7/lean-cbcl/LeanCbcl/StateRefinement.lean\#L243}{general
  refinement theorem} and its
  \href{https://git.anuna.io/anuna-research/cbcl-rs/src/commit/90aa20f78868bf5cf3ef42534a998cf6d12661b7/lean-cbcl/LeanCbcl/StateRefinement.lean\#L296}{integer-counter
  instance}.}

\textbf{The certified bounded-counter:} The counter in the previous
example cannot enforce a ceiling because two individually valid
increments can together exceed it. Figure
\ref{fig:bounded-counter-operation} shows how validators reserve rights
for competing transfers. Alice holds rights to 100 units and proposes
two transfers of 60, one to Bob and one to Carol. Both proposals meet
the admission rules. Three of four validators must sign to certify a
reservation, and one validator may cheat.

\begingroup
\floatplacement{figure}{H}
\setlength{\intextsep}{6pt}
\setlength{\abovecaptionskip}{4pt}

\begin{figure}
\centering
\includegraphics[width=1\linewidth,height=\textheight,keepaspectratio,alt={Reservation votes for p (Bob) and q (Carol). The faulty validator V3* signs both proposals. Bob's transfer gets the three votes needed for a reservation certificate. Carol's gets two, and V2's reservation for it remains outstanding until certified cancellation.}]{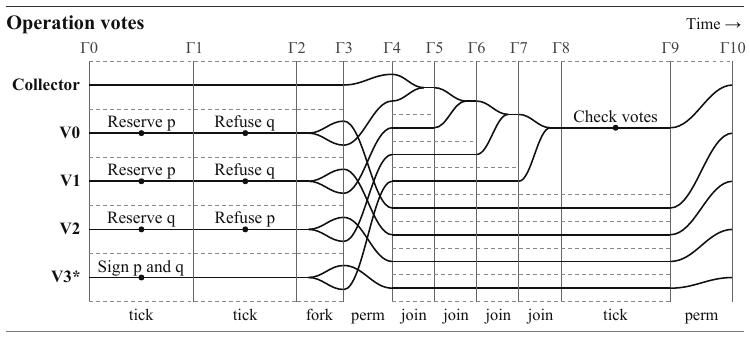}
\caption{Reservation votes for \(p\) (Bob) and \(q\) (Carol). The faulty
validator V3* signs both proposals. Bob's transfer gets the three votes
needed for a reservation certificate. Carol's gets two, and V2's
reservation for it remains outstanding until certified
cancellation.}\label{fig:bounded-counter-operation}
\end{figure}

\endgroup

Each honest validator can reserve up to two thirds of Alice's allocation
for this version and records each reservation before signing so it
survives a crash. Their combined reservations are therefore bounded
above by 200 rights. Every certified transfer charges its full amount to
at least two of them, so together the certificates can cover at most 100
rights before any cancellations. For \(3f+1\) validators with at most
\(f\) faulty, the threshold is \(2f+1\) distinct signatures and the
local budget is \(\frac{f+1}{2f+1}\) of the allocation (Balegas et al.
2015; Castro and Liskov 1999; Sridhar, Sonnino, and Kokoris-Kogias
2025). \footnote{See the
  \href{https://git.anuna.io/anuna-research/cbcl-rs/src/commit/90aa20f78868bf5cf3ef42534a998cf6d12661b7/lean-cbcl/LeanCbcl/ValidatorBudget.lean\#L123}{certified
  spending bound} and the
  \href{https://git.anuna.io/anuna-research/cbcl-rs/src/commit/90aa20f78868bf5cf3ef42534a998cf6d12661b7/lean-cbcl/LeanCbcl/ConsensusFree/MultiParent.lean\#L740}{funded
  finalisation theorem} in the quorum model.}

After receiving the reservation certificate for Bob's transfer, the
three honest validators sign its effects. Their signatures form the
effects certificate that finalises the funded transfer. Alice has 40
rights, Bob 60 and Carol none. The host must wait for that certificate
before sending a request to an external payment service. The effects of
that external payment are the obligation of the host and payment service
(Anuna Research 2026).

\section{Formal Guarantees and Implementation
Tests}\label{formal-guarantees-and-implementation-tests}

\par\penalty0

\subsection{Mechanised Models and Proof
Boundaries}\label{proof-boundaries}

The tables follow the \hyperref[stratified-admission]{admission model}.
A history is \emph{closed} if it contains every predecessor its acts
cite, and \emph{safe} if every act obeys the protocol.

\protect\phantomsection\label{proofs-full-recognition}
\begingroup
\renewcommand{\arraystretch}{1.15}
\begin{longtable}[]{@{}
  >{\raggedright\arraybackslash}p{(\linewidth - 2\tabcolsep) * \real{0.2600}}
  >{\raggedright\arraybackslash}p{(\linewidth - 2\tabcolsep) * \real{0.7400}}@{}}
\toprule\noalign{}
\begin{minipage}[b]{\linewidth}\raggedright
\textbf{Full recognition (\(\Sigma^*\to L_E\))}
\end{minipage} & \begin{minipage}[b]{\linewidth}\raggedright
Statement or proof sketch
\end{minipage} \\
\midrule\noalign{}
\endhead
\bottomrule\noalign{}
\endlastfoot
\textbf{After finitely many dialect installations, \(L_E\) is
deterministic context-free.} & \textbf{1. Dialect selection.} In
\texttt{(lang\ D\ e)}, the single name token \texttt{D} selects the
grammar for \texttt{e}. Distinct one-token names are prefix-free, giving
a marked union (Harrison 1978, 346).\newline{}\mbox{}\textbf{2. Finite
stack alphabet.} Each completed child contributes one Boolean per
installed dialect and one for the unscoped grammar. Each open list has a
fixed-size record. Its child count is capped at three, and its other
fields have finite ranges. For a fixed environment, every stack entry
therefore comes from a finite set.\newline{}\mbox{}\textbf{3. Agreement
with the decoder.} An atom updates the current record. An opening
parenthesis saves the record and starts a new one. A closing parenthesis
combines the completed child with its parent. Both machines reject an
unmatched closing parenthesis. Their initial states agree, and each
token preserves agreement. After finite-state lexing, the recogniser
accepts the input exactly when it has one admissible root and no lists
remain open. \\
\midrule
\textbf{Lookup by dialect name.} & Each installed dialect has a
different name. If the installer adds a dialect at the end of the list,
each previously resolved name identifies the same dialect as before. \\
\end{longtable}
\endgroup

\protect\phantomsection\label{proofs-authenticated-receipt}
\begingroup
\renewcommand{\arraystretch}{1.15}
\begin{longtable}[]{@{}
  >{\raggedright\arraybackslash}p{(\linewidth - 2\tabcolsep) * \real{0.2600}}
  >{\raggedright\arraybackslash}p{(\linewidth - 2\tabcolsep) * \real{0.7400}}@{}}
\toprule\noalign{}
\begin{minipage}[b]{\linewidth}\raggedright
\textbf{Authenticated receipt (\(L_E\to S\))}
\end{minipage} & \begin{minipage}[b]{\linewidth}\raggedright
Statement
\end{minipage} \\
\midrule\noalign{}
\endhead
\bottomrule\noalign{}
\endlastfoot
\textbf{Authenticated records.} & At each step, the local store \(S\) of
a participant contains only authenticated acts. Each address in \(S\)
identifies at most one act. This result uses two assumptions about
addresses and signatures. Equal addresses identify the same act (A1). If
the signature check passes, the claimed key holder signed the
attestation for the act (A2). Admission also includes a check of the
signer's authority for the claimed role. \\
\end{longtable}
\endgroup

\protect\phantomsection\label{proofs-role-conformance}
\begingroup
\renewcommand{\arraystretch}{1.15}
\begin{longtable}[]{@{}
  >{\raggedright\arraybackslash}p{(\linewidth - 2\tabcolsep) * \real{0.2600}}
  >{\raggedright\arraybackslash}p{(\linewidth - 2\tabcolsep) * \real{0.7400}}@{}}
\toprule\noalign{}
\begin{minipage}[b]{\linewidth}\raggedright
\textbf{Role conformance (\(S\to A\))}
\end{minipage} & \begin{minipage}[b]{\linewidth}\raggedright
Statement or proof sketch
\end{minipage} \\
\midrule\noalign{}
\endhead
\bottomrule\noalign{}
\endlastfoot
\textbf{Projection and union are inverse operations.} & The protocol
must have causal locality.\newline{}\mbox{}\textbf{1. From a history to
role views.} Start with a safe, closed history. The view for each role
contains the acts for which that role is an endpoint. If an act \(m\)
cites a predecessor \(p\), the closed history contains \(p\). The role
and citation checks pass for these acts. Causal locality then puts \(p\)
in the view of each endpoint of \(m\). For each act in a view, its
citations identify the same types as in the history. Thus the act stays
valid in that view.\newline{}\mbox{}\textbf{2. From role views to a
history.} Start with compatible, safe, closed views. Each act belongs to
a view that contains all its predecessors. The union contains the same
cited types for that act. Thus the union is safe and
closed.\newline{}\mbox{}\textbf{3. Recovery of the history and views.}
Each act has a sender, so the union of the projections gives the initial
history. In compatible views, each act occurs in the view of each of its
endpoints. Only endpoints have the act in their views. Thus projection
of the union gives each role the same view as before. \\
\midrule
\textbf{Attribution of an exclusive choice.} & If two branches clash in
a safe, closed history, the history contains two acts in direct
conflict. If their exclusive types specify the same sending role, that
role sent the two acts. Attribution to one key is possible only if the
same public key validates the two signatures. \\
\end{longtable}
\endgroup

\protect\phantomsection\label{proofs-causal-evidence}
\begingroup
\renewcommand{\arraystretch}{1.15}
\begin{longtable}[]{@{}
  >{\raggedright\arraybackslash}p{(\linewidth - 2\tabcolsep) * \real{0.2600}}
  >{\raggedright\arraybackslash}p{(\linewidth - 2\tabcolsep) * \real{0.7400}}@{}}
\toprule\noalign{}
\begin{minipage}[b]{\linewidth}\raggedright
\textbf{Causal evidence (\(S\to A\))}
\end{minipage} & \begin{minipage}[b]{\linewidth}\raggedright
Statement or proof sketch
\end{minipage} \\
\midrule\noalign{}
\endhead
\bottomrule\noalign{}
\endlastfoot
\textbf{Only an Unknown verdict can change when the store grows.} & Use
the same act \(m\) and the same predecessor rule \(P\) in stores \(S\)
and \(T\). The verdict in \(S\) is \(v_P(S)\). The stores satisfy
\(S\subseteq T\), so \(T\) contains each act in \(S\). Each address in
\(T\) identifies at most one act (A1).\newline{}\mbox{}\textbf{1. Basic
rules.} The \texttt{begin} rule uses only \(m\). If a rule specifies one
address, a citation with an incorrect shape gives Violation in the two
stores. If \(m\) cites one address and \(S\) lacks the act at that
address, the verdict in \(S\) is Unknown. If \(S\) contains that act,
\(T\) contains the same act by A1. The type check then gives the same
verdict.\newline{}\mbox{}\textbf{2. Compound rules.} If the subrules
keep their Valid and Violation verdicts, the compound rule also keeps
these verdicts. A conjunction gives Valid if all subrules give Valid. It
gives Violation if at least one subrule gives Violation. A disjunction
gives Valid if at least one subrule gives Valid. It gives Violation if
all subrules give Violation. An empty conjunction gives Valid. An empty
disjunction gives Violation.\newline{}\mbox{}\textbf{3. All rules.} By
structural induction, \(v_P(S)\sqsubseteq_k v_P(T)\). The relation
\(u\sqsubseteq_k v\) means that \(u\) is Unknown or \(u=v\). \\
\midrule
\textbf{Selective disclosure.} & For a given act and protocol, compare
the disclosed evidence with the full view. The disclosure must resolve
each citation and authenticate the same predecessor types as the full
view. Then the two views give the same causal verdict. \\
\midrule
\textbf{Least admissible history.} & Start with an empty accepted set.
In each round, use the same admission rules on the finite store \(S\).
Each round that changes the accepted set adds at least one new act from
\(S\). After at most \(\lvert S\rvert\) such rounds, the accepted set
reaches its least fixed point \(A(S)\). \\
\midrule
\textbf{Independence from display data.} & For each history, list the
address, verb, signer and citations of each earlier act in order. If the
lists are the same, the admission decision for a given candidate is the
same. The displayed values can be different. \\
\midrule
\textbf{A common arrival order.} & In a causal trace, the prerequisites
for each step occur before that step. One causal trace contains all the
steps that the checker accepts. A declared step occurs in a causal trace
if and only if the checker accepts it. \\
\midrule
\textbf{Progress of role obligations.} & Start with a safe, closed
history that grows by valid admissions. A finite tree of promised acts
gives the prerequisites for an act that fulfils the obligation. The root
is that act. Each act passes its role and causal checks when its
citations resolve. Participants must produce each promised act that
stays enabled. With this condition, they fulfil the obligation after a
finite number of steps. \\
\end{longtable}
\endgroup

\protect\phantomsection\label{proofs-state-observation}
\begingroup
\renewcommand{\arraystretch}{1.15}
\begin{longtable}[]{@{}
  >{\raggedright\arraybackslash}p{(\linewidth - 2\tabcolsep) * \real{0.2600}}
  >{\raggedright\arraybackslash}p{(\linewidth - 2\tabcolsep) * \real{0.7400}}@{}}
\toprule\noalign{}
\begin{minipage}[b]{\linewidth}\raggedright
\textbf{State observation (\(A\to\sigma\))}
\end{minipage} & \begin{minipage}[b]{\linewidth}\raggedright
Statement or proof sketch
\end{minipage} \\
\midrule\noalign{}
\endhead
\bottomrule\noalign{}
\endlastfoot
\textbf{Field summaries after a merge.} & The function \(\kappa\) gives
the summary for one field. Let \(A\) and \(B\) be finite, closed
accepted histories. The summary of their union is the join of their
summaries, \(\kappa(A\cup B)=\kappa(A)\sqcup\kappa(B)\). Replicas with
the same accepted set and the same display rule show the same value. \\
\midrule
\textbf{Values of compiled fields.} & Each act in the input has a unique
address. For each well-formed clause over the 16 native rules, the
compiled field gives the value that the clause specifies. \\
\midrule
\textbf{Writes that an intent supersedes.} & Use a fixed verb, key and
deletion policy. If binding succeeds, the list contains the addresses of
all the current writes that the intent supersedes. The list contains
only those addresses. With A1, an unseen concurrent write is absent from
the list. \\
\midrule
\textbf{Selection of a register write.} & Each act in the history has a
unique address. The register selects from the surviving writes in the
requested scope. If the scope contains a surviving write, the register
selects the unique maximum. It compares physical time first, then the
logical counter, then the signer, then the address. If none survive, the
register gives no write. \\
\midrule
\textbf{Agreement and faults in threshold reads.} & Use an eligible
field with a greatest element \(\top\) that indicates conflict. The
field has a fixed list of pairwise incompatible
alternatives.\newline{}\mbox{}\textbf{1. Bounds on the merged summary.}
History \(A\) reaches alternative \(q\), and history \(B\) reaches
alternative \(r\). The read and merge laws give
\(q\sqcup r\leq\kappa(A)\sqcup\kappa(B)=\kappa(A\cup B)\).\newline{}\mbox{}\textbf{2.
Different alternatives.} If \(q\ne r\), incompatibility gives
\(q\sqcup r=\top\). By step 1, the merged summary is
\(\top\).\newline{}\mbox{}\textbf{3. A read after the history grows.}
Now let \(B\) contain \(A\), where \(A\) reaches \(q\). A dependency
fault or a summary of \(\top\) causes the read on \(B\) to report a
fault. If neither condition holds, \(q\leq\kappa(B)\), so the search
finds an alternative. A different alternative would give
\(\kappa(B)=\top\) by step 2, because \(A\cup B=B\). Thus the search
gives \(q\). \\
\midrule
\textbf{Fault at a named threshold.} & Two histories and their common
extension have causal ranks and consistent addresses. The same threshold
declaration compiles on all three. If the two histories reach different
alternatives, the extension reports a fault at the declared output. A
compiled conjunction reports the union of the evidence from each child
that reports a fault. \\
\midrule
\textbf{Agreement at a freeze act.} & Two closed histories contain the
same immutable freeze act. Its causal past contains the same acts in the
two histories. A field that uses only those acts gives the same value in
each history. \\
\midrule
\textbf{Replay of fault witnesses.} & The source and receiver have
valid, closed histories. The acts in these histories come from the same
set of immutable acts. Each act in the source history has a unique
address. Each designated opener has a root ancestor. The same
declarations compile on the two histories. If the receiver accepts the
fault witnesses from the source, it reports a fault at the same output
with at least those witnesses. \\
\midrule
\textbf{Bounded-counter reads.} & Each fact has a unique identifier. The
installation conditions hold, and the input is within the specified size
limits. The native read reports a fault if and only if a specified
failure occurs. A ready read gives the floor plus the sum of the account
rights. \\
\end{longtable}
\endgroup

An agent can accept a transfer proposal before the host receives an
effects certificate. The last table gives the conditions for permitted
business operations, limits on certified spending and completion at the
owner.

\protect\phantomsection\label{proofs-execution-and-effects}
\begingroup
\renewcommand{\arraystretch}{1.15}
\begin{longtable}[]{@{}
  >{\raggedright\arraybackslash}p{(\linewidth - 2\tabcolsep) * \real{0.2600}}
  >{\raggedright\arraybackslash}p{(\linewidth - 2\tabcolsep) * \real{0.7400}}@{}}
\toprule\noalign{}
\begin{minipage}[b]{\linewidth}\raggedright
\textbf{Execution refinement}
\end{minipage} & \begin{minipage}[b]{\linewidth}\raggedright
Statement or proof sketch
\end{minipage} \\
\midrule\noalign{}
\endhead
\bottomrule\noalign{}
\endlastfoot
\textbf{Conditions for a run to satisfy the business specification.} &
The set of accepted acts determines the business state. For example, a
counter gives the sum of the signed amounts of those
acts.\newline{}\mbox{}\textbf{1. Initial state.} The initial set must
give a permitted business state. For the counter, the empty set gives
zero.\newline{}\mbox{}\textbf{2. First acceptance of an act.} The
business specification gives a transition rule for each act. When the
protocol first accepts an act, the current and next business states must
satisfy that rule. For example, an increment of three takes the counter
from four to seven.\newline{}\mbox{}\textbf{3. Other steps.} Receipt,
waiting, rejection, idle steps and duplicate deliveries keep the same
accepted set. Thus the business state stays the same. If the protocol
receives the same increment again, the counter stays at seven. Each such
step is a \emph{stuttering step}.\newline{}\mbox{}If conditions 1 and 2
hold, each run starts in a permitted state. Each step is a stuttering
step or implements the business rule for the act that the protocol
accepts. \\
\midrule
\textbf{Limit on certified debits.} & There are \(3f+1\) validators, of
which at most \(f\) are faulty. A debit certificate must have votes from
at least \(2f+1\) different validators. Take a group of \(2f+1\) honest
validators. Each validator in this group keeps a charge for each debit
it signed in the batch. Its total charge must be at most
\((f+1)R/(2f+1)\). Then the total certified debit in the batch is at
most the allocation \(R\). \\
\midrule
\textbf{Finality after cancellation.} & Of the \(3f+1\) validators, at
most \(f\) are faulty. Each certificate must have votes from at least
\(2f+1\) different validators. Honest validators keep a durable record
of their votes. If a spend has a cancellation certificate, it cannot
receive an effects certificate at that step or at a subsequent step. \\
\midrule
\textbf{Balance after a change of allocation.} & In the versioned quorum
model, the initial rights are \(b_0\). The total finalised credits are
\(C\), and the total finalised debits are \(D\). In each reachable
state, \(b_0+C-D\geq 0\). This bound also holds after a change of
allocation. \\
\midrule
\textbf{Completion at a correct owner.} & The queue is finite and uses
first-in, first-out order. At admission, the system reserves funds for
the request. The signing capacity is sufficient for each batch limit.
The system keeps the credit evidence. An honest quorum that includes the
owner's validator is available. With fair service, the owner records
receipt of the effects certificate for each admitted request after a
finite number of steps. The owner keeps that record. \\
\end{longtable}
\endgroup

\subsection{Reference Implementation and Shared
Bindings}\label{reference-implementation-and-shared-bindings}

The canonical CBCL parser is implemented in Rust, exposing parsing,
dialect checks, role and causal verification, state interpretation, the
message store and bindings for WebAssembly, C, and Erlang (Anuna
Research 2026). A JavaScript SDK consumes the WebAssembly module and
provides types for TypeScript. The JavaScript library exposes
cbcl/object for creating or parsing dialects and cbcl/view for
integrating dialect interactions with user interfaces. CBCL dialect
contracts are versioned, with long-term language editions intended to
provide a stable basis for adopting CBCL in long-lived infrastructure
projects.

\subsection{Conformance and Adversarial
Evaluation}\label{conformance-and-adversarial-evaluation}

The published test record reports 8,986 comparisons between the Rust
flat-contract evaluator and an independent Lean oracle, varying the
contract, input value and work allowance. When a mutation changed an
inclusive integer bound to a strict one, the two evaluators disagreed at
the bound. The same record reports 19 passing parser acceptance tests
for flat contracts, with one fixture-authoring test ignored. \footnote{See
  the
  \href{https://git.anuna.io/anuna-research/cbcl-rs/src/commit/90aa20f78868bf5cf3ef42534a998cf6d12661b7/proofs/flat-contracts/mechanisation.md\#user-content-executable-evidence}{test
  cases and mutation result}.}

\section{Implications for Alignment and
Limitations}\label{implications-for-alignment-and-limitations}

CBCL lets heterogeneous agents verify that interaction protocols are
followed as agreed upon. The application of protocol state to external
effects is a separate host enforcement obligation. CBCL does not stop
agents from producing conformant messages with deceptive content.

\subsection{Public Conformance During Protocol
Adaptation}\label{public-conformance-during-protocol-adaptation}

Agents can inspect the protocol of a proposed dialect, including its
roles, causal sequence, permissions and state rules. Agents can apply
local trust policies to only install dialects from sources they trust,
however, dialect installation preserves key invariants to ensure CBCL
parser safety regardless of whether the dialect is from a trusted or
untrusted source. Each message thread in a dialect assigns roles to
specific cryptographic identities linked to a given agent. Observers
with the same thread history and dialect can independently verify
conformance and reach the same verdict.

\subsection{Contract Authority and the Limits of
Conformance}\label{contract-authority-and-the-limits-of-conformance}

A valid dialect may pass structural checks, yet still permit unwanted
outcomes. For example, a deceptive claim about the world such as a false
invoice, may be valid under some interaction protocol within a dialect,
yet be an act of fraud. A signature identifies a signing key, but what
authority that key has is a separate concern. Agents may perform
interaction protocols whilst strategically withholding optional
information or choosing favourable inputs to their messages. If the
intended outcome depends on truthful statements made by each
participant, additional mechanisms may be required.

\subsection{Liveness, External Effects, and Boundary
Bypass}\label{liveness-external-effects-and-boundary-bypass}

An interaction protocol can be enactable, yet stall if an agent fails to
perform their role. Liveness and eventual consistency depend on both
fair work and fair and eventual delivery of messages. A host may
interpret a text field as a program in a Turing-complete language.
Checking the CBCL message format alone gives no guarantee about the
behaviour of that program. \texttt{types} provide dialect authors a way
to restrict the language grammar of the message fields carried within a
dialect. Interaction protocols must be paired with host enforcement to
align the intended external effects with dialect state observations.

\section{Conclusion}\label{conclusion}

Weird machines arise when crafted input can drive an implementation into
states that its designers never intended. For an agent, the protocol by
which it communicates can be restricted in order to make those illegal
states unreachable. Inter-agent communication today accepts effectively
unrestricted input and the consequences are that crafted messages can
cause agents to execute the instructions of an attacker. But the reason
for this choice of unrestricted input is that LLM agent capabilities are
discovered via elicitation and experimentation. Therefore, to be useful,
an agent communication protocol must afford for the runtime adaptation
of new interactions.

To answer these challenges, we have presented CBCL, inspired by
McCarthy's requirements for an inter-agent communication language and
with the security requirements of an adversarial, open network. Agents
can learn new interaction protocols at runtime while preserving
decidable message recognition. CBCL's stratified admission model and
pipeline handle input from byte recognition, admission, interpretation,
to state observation. The Causal Lattice Observation Kernel provides
public semantics for state rules. Signed acts let participants check
obligations and attribute violations. State rules for non-monotone
invariants such as the bounded-counter, prevent the double-spending of
an allocated resource with at most \(f\) Byzantine validators in a
committee of \(3f+1\), using quorum certificates rather than a global
transaction order, as in consensusless settlement systems (Baudet,
Danezis, and Sonnino 2020; Sridhar, Sonnino, and Kokoris-Kogias 2025).
Future work will provide an empirical evaluation, and investigate
methods to generate dialects for particular domains and determine how
those dialects affect the collective behaviour of a group of agents.

\section*{Acknowledgements}\label{acknowledgements}
\addcontentsline{toc}{section}{Acknowledgements}

I thank Aaron J. Snoswell for co-authoring our earlier CBCL submission
to NeurIPS. Thanks to Claire Barnes, David Factor, Mat Mytka, Viveka
Weiley, Mark Pesce, and DZJ for helpful discussions. Thanks to the
LangSec community for providing the insights and feedback on an earlier
version of this work.

\section*{Declaration of AI Use}\label{declaration-of-ai-use}
\addcontentsline{toc}{section}{Declaration of AI Use}

Approximately 95\% of the text of this manuscript was written by the
author. AI assistants were used elsewhere in this work: assisting with
the Lean formalisation, contributing to the reference implementation,
aiding in literature review, laying out the figures, and preparing
working notes and section orderings that the author consulted while
writing. Tools used include Anthropic's Claude Code, OpenAI's Codex and
the author's own tooling. All work was directed, reviewed, and validated
by the author. The author takes full responsibility for the content of
this publication.

\section*{References}\label{references}
\addcontentsline{toc}{section}{References}

\newcommand{\printreferenceurl}[1]{%
  \begingroup\addtolength{\linewidth}{-0.4em}%
  \pandocbounded{\referenceurltext{#1}}\endgroup}
\AddToHook{env/CSLReferences/begin}{%
  \raggedright
  \let\referenceurltext\Hurl
  \let\Hurl\printreferenceurl}

\protect\phantomsection\label{refs}


\begin{CSLReferences}{1}{0}
\bibitem[\citeproctext]{ref-abadi1988refinement}
Abadi, Martín, and Leslie Lamport. 1988. {``The Existence of Refinement
Mappings.''} Research Report 29. Digital Equipment Corporation, Systems
Research Center.
\url{https://lamport.azurewebsites.net/pubs/abadi-existence.pdf}.

\bibitem[\citeproctext]{ref-allen2025exodus}
Allen, Christopher. 2025. {``Beyond {Bitcoin}: Engineering Exodus
Protocols for Coordination \& Identity.''} TABConf.
\url{https://developer.blockchaincommons.com/assets/pdfs/2025-10-tabconf-bb.pdf}.

\bibitem[\citeproctext]{ref-anthropic2024mcp}
Anthropic. 2024. {``{Model Context Protocol} Specification.''}
\url{https://modelcontextprotocol.io/specification/2024-11-05}.

\bibitem[\citeproctext]{ref-cbclrs}
Anuna Research. 2026. {``{CBCL} Rust Reference Implementation and Lean
Models.''} \url{https://git.anuna.io/anuna-research/cbcl-rs/}.

\bibitem[\citeproctext]{ref-balegas2015boundedcounter}
Balegas, Valter, Diogo Serra, Sérgio Duarte, Carla Ferreira, Marc
Shapiro, Rodrigo Rodrigues, and Nuno Preguiça. 2015. {``Extending
Eventually Consistent Cloud Databases for Enforcing Numeric
Invariants.''} In \emph{2015 IEEE 34th Symposium on Reliable Distributed
Systems (SRDS)}, 31--36. IEEE.
\url{https://doi.org/10.1109/SRDS.2015.32}.

\bibitem[\citeproctext]{ref-baryam1997dynamics}
Bar-Yam, Yaneer. 1997. \emph{Dynamics of Complex Systems}. Studies in
Nonlinearity. Reading, MA: Addison-Wesley.

\bibitem[\citeproctext]{ref-baudet2020fastpay}
Baudet, Mathieu, George Danezis, and Alberto Sonnino. 2020.
{``{FastPay}: High-Performance {Byzantine} Fault Tolerant Settlement.''}
In \emph{Proceedings of the 2nd ACM Conference on Advances in Financial
Technologies (AFT '20)}, 163--77. ACM.
\url{https://doi.org/10.1145/3419614.3423249}.

\bibitem[\citeproctext]{ref-beck2019hourglass}
Beck, Micah. 2019. {``On the Hourglass Model.''} \emph{Communications of
the ACM} 62 (7): 48--57. \url{https://doi.org/10.1145/3274770}.

\bibitem[\citeproctext]{ref-benet2023multihash}
Benet, Juan, and Manu Sporny. 2023. {``The {Multihash} Data Format.''}
Internet-Draft draft-multiformats-multihash-07. Internet Engineering
Task Force.
\url{https://datatracker.ietf.org/doc/html/draft-multiformats-multihash-07}.

\bibitem[\citeproctext]{ref-bernerslee1994web}
Berners-Lee, Tim, Robert Cailliau, Ari Luotonen, Henrik Frystyk Nielsen,
and Arthur Secret. 1994. {``The {World-Wide Web}.''}
\emph{Communications of the ACM} 37 (8): 76--82.
\url{https://doi.org/10.1145/179606.179671}.

\bibitem[\citeproctext]{ref-birkhoff1935structure}
Birkhoff, Garrett. 1935. {``On the Structure of Abstract Algebras.''}
\emph{Proceedings of the Cambridge Philosophical Society} 31 (4):
433--54. \url{https://doi.org/10.1017/S0305004100013463}.

\bibitem[\citeproctext]{ref-bratus2009hackerresearch}
Bratus, Sergey. 2009. {``What Hacker Research Taught Me.''} Invited
talk, RSS 2009 (presentation slides).
\url{https://sergey.cs.dartmouth.edu/hc/rss-hacker-research.pdf}.

\bibitem[\citeproctext]{ref-carbone2007epp}
Carbone, Marco, Kohei Honda, and Nobuko Yoshida. 2007. {``Structured
Communication-Centred Programming for Web Services.''} In
\emph{Programming Languages and Systems (ESOP 2007)}, 2--17.
\url{https://doi.org/10.1007/978-3-540-71316-6_2}.

\bibitem[\citeproctext]{ref-carbone2013deadlock}
Carbone, Marco, and Fabrizio Montesi. 2013.
{``Deadlock-Freedom-by-Design: Multiparty Asynchronous Global
Programming.''} In \emph{Principles of Programming Languages (POPL)},
263--74. \url{https://doi.org/10.1145/2429069.2429101}.

\bibitem[\citeproctext]{ref-castro1999pbft}
Castro, Miguel, and Barbara Liskov. 1999. {``Practical Byzantine Fault
Tolerance.''} In \emph{Proceedings of the 3rd Symposium on Operating
Systems Design and Implementation (OSDI 99)}, 173--86. New Orleans, LA:
USENIX Association.
\url{https://www.usenix.org/conference/osdi-99/practical-byzantine-fault-tolerance}.

\bibitem[\citeproctext]{ref-chomsky1959formal}
Chomsky, Noam. 1959. {``On Certain Formal Properties of Grammars.''}
\emph{Information and Control} 2 (2): 137--67.
\url{https://doi.org/10.1016/S0019-9958(59)90362-6}.

\bibitem[\citeproctext]{ref-chopra2025orchestration}
Chopra, Ayush, Santanu Bhattacharya, Joel Z. Leibo, and Ramesh Raskar.
2025. {``Levels of Social Orchestration for Agentic Systems.''}
\url{https://lpm.media.mit.edu/agentic_draft.pdf}.

\bibitem[\citeproctext]{ref-conway2012bloomL}
Conway, Neil, William R. Marczak, Peter Alvaro, Joseph M. Hellerstein,
and David Maier. 2012. {``Logic and Lattices for Distributed
Programming.''} In \emph{Proceedings of the Third ACM Symposium on Cloud
Computing (SoCC '12)}. ACM.
\url{https://doi.org/10.1145/2391229.2391230}.

\bibitem[\citeproctext]{ref-darpa2025resilience}
DARPA. 2025. {``Ushering in the New Era of Cyber Resilience.''} June 26,
2025.
\url{https://www.darpa.mil/news/2025/ushering-new-era-cyber-resilience}.

\bibitem[\citeproctext]{ref-finin1994kqml}
Finin, Tim, Richard Fritzson, Don McKay, and Robin McEntire. 1994.
{``{KQML} as an Agent Communication Language.''} In \emph{Proceedings of
the Third International Conference on Information and Knowledge
Management}, 456--63. ACM. \url{https://doi.org/10.1145/191246.191322}.

\bibitem[\citeproctext]{ref-flatt2012creating}
Flatt, Matthew. 2012. {``Creating Languages in {Racket}.''}
\emph{Communications of the ACM} 55 (1): 48--56.
\url{https://doi.org/10.1145/2063176.2063195}.

\bibitem[\citeproctext]{ref-fipa2002acl}
Foundation for Intelligent Physical Agents. 2002a. {``{FIPA} {ACL}
Message Structure Specification.''} Standard SC00061G.
\url{https://ppgia.pucpr.br/~fabricio/ftp/Aulas/Mestrado/AS/Aula3/SC00061G_FIPA_ACL.pdf}.

\bibitem[\citeproctext]{ref-fipa2002cal}
---------. 2002b. {``{FIPA} Communicative Act Library Specification.''}
Standard SC00037J.
\url{https://www.ppgia.pucpr.br/~fabricio/ftp/Aulas/Mestrado/AS/Aula3/SC00037J_FIPA_Performativas_Spec.pdf}.

\bibitem[\citeproctext]{ref-ginsburg1966deterministic}
Ginsburg, Seymour, and Sheila Greibach. 1966. {``Deterministic Context
Free Languages.''} \emph{Information and Control} 9 (6): 620--48.
\url{https://doi.org/10.1016/S0019-9958(66)80019-0}.

\bibitem[\citeproctext]{ref-greshake2023indirect}
Greshake, Kai, Sahar Abdelnabi, Shailesh Mishra, Christoph Endres,
Thorsten Holz, and Mario Fritz. 2023. {``Not What You've Signed up for:
Compromising Real-World {LLM}-Integrated Applications with Indirect
Prompt Injection.''} arXiv:2302.12173v2.
\url{https://arxiv.org/abs/2302.12173v2}.

\bibitem[\citeproctext]{ref-haeberlen2007peerreview}
Haeberlen, Andreas, Petr Kouznetsov, and Peter Druschel. 2007.
{``{PeerReview}: Practical Accountability for Distributed Systems.''} In
\emph{Proceedings of the 21st ACM SIGOPS Symposium on Operating Systems
Principles (SOSP '07)}, 175--88. ACM.
\url{https://doi.org/10.1145/1294261.1294279}.

\bibitem[\citeproctext]{ref-halpern1990knowledge}
Halpern, Joseph Y., and Yoram Moses. 1990. {``Knowledge and Common
Knowledge in a Distributed Environment.''} \emph{Journal of the ACM} 37
(3): 549--87. \url{https://doi.org/10.1145/79147.79161}.

\bibitem[\citeproctext]{ref-harrison1978formal}
Harrison, Michael A. 1978. \emph{Introduction to Formal Language
Theory}. Addison-Wesley.
\url{https://dept-info.labri.fr/~ges/ENSEIGNEMENT/STAGELICENCE17/HARRISON/Harrison.pdf}.

\bibitem[\citeproctext]{ref-hellerstein2019calm}
Hellerstein, Joseph M., and Peter Alvaro. 2019. {``Keeping {CALM}: When
Distributed Consistency Is Easy.''} arXiv:1901.01930v2.
\url{https://arxiv.org/abs/1901.01930v2}.

\bibitem[\citeproctext]{ref-hewitt1973actors}
Hewitt, Carl, Peter Bishop, and Richard Steiger. 1973. {``A Universal
Modular {ACTOR} Formalism for Artificial Intelligence.''} In
\emph{Proceedings of the Third International Joint Conference on
Artificial Intelligence}, 235--45.
\url{https://www.ijcai.org/Proceedings/73/Papers/027B.pdf}.

\bibitem[\citeproctext]{ref-holland1992adaptation}
Holland, John H. 1992. \emph{Adaptation in Natural and Artificial
Systems: An Introductory Analysis with Applications to Biology, Control,
and Artificial Intelligence}. Cambridge, MA: MIT Press.
\url{https://doi.org/10.7551/mitpress/1090.001.0001}.

\bibitem[\citeproctext]{ref-honda2008multiparty}
Honda, Kohei, Nobuko Yoshida, and Marco Carbone. 2008. {``Multiparty
Asynchronous Session Types.''} In \emph{Proceedings of the 35th ACM
SIGPLAN-SIGACT Symposium on Principles of Programming Languages (POPL)},
273--84. \url{https://doi.org/10.1145/1328438.1328472}.

\bibitem[\citeproctext]{ref-honda2016multiparty}
---------. 2016. {``Multiparty Asynchronous Session Types.''}
\emph{Journal of the ACM} 63 (1): 9:1--67.
\url{https://doi.org/10.1145/2827695}.

\bibitem[\citeproctext]{ref-kephart2003vision}
Kephart, J. O., and D. M. Chess. 2003. {``The Vision of Autonomic
Computing.''} \emph{Computer} 36 (1): 41--50.
\url{https://doi.org/10.1109/MC.2003.1160055}.

\bibitem[\citeproctext]{ref-kleene1952metamathematics}
Kleene, Stephen Cole. 1952. \emph{Introduction to Metamathematics}.
Amsterdam; Groningen; New York: North-Holland; P. Noordhoff; D. Van
Nostrand.
\url{https://shop.elsevier.com/books/introduction-to-metamathematics/kleene/978-0-7204-2103-3}.

\bibitem[\citeproctext]{ref-kleinberg1999web}
Kleinberg, Jon M., Ravi Kumar, Prabhakar Raghavan, Sridhar Rajagopalan,
and Andrew S. Tomkins. 1999. {``The {Web} as a Graph: Measurements,
Models, and Methods.''} In \emph{Computing and Combinatorics:
Proceedings of the 5th Annual International Conference (COCOON '99)},
1--17. Springer. \url{https://doi.org/10.1007/3-540-48686-0_1}.

\bibitem[\citeproctext]{ref-kleinberg2024generation}
Kleinberg, Jon, and Sendhil Mullainathan. 2024. {``Language Generation
in the Limit.''} arXiv:2404.06757.
\url{https://doi.org/10.48550/arXiv.2404.06757}.

\bibitem[\citeproctext]{ref-korte1991greedoids}
Korte, Bernhard, László Lovász, and Rainer Schrader. 1991.
\emph{Greedoids}. Vol. 4. Algorithms and Combinatorics. Berlin:
Springer. \url{https://doi.org/10.1007/978-3-642-58191-5}.

\bibitem[\citeproctext]{ref-kulkarni2014hlc}
Kulkarni, Sandeep S., Murat Demirbas, Deepak Madappa, Bharadwaj Avva,
and Marcelo Leone. 2014. {``Logical Physical Clocks.''} In
\emph{Principles of Distributed Systems (OPODIS 2014)}, 8878:17--32.
Lecture Notes in Computer Science. Springer.
\url{https://doi.org/10.1007/978-3-319-14472-6_2}.

\bibitem[\citeproctext]{ref-kuper2013lvars}
Kuper, Lindsey, and Ryan R. Newton. 2013. {``{LVars}: Lattice-Based Data
Structures for Deterministic Parallelism.''} In \emph{Proceedings of the
2nd ACM SIGPLAN Workshop on Functional High-Performance Computing (FHPC
'13)}, 71--84. ACM. \url{https://doi.org/10.1145/2502323.2502326}.

\bibitem[\citeproctext]{ref-kuper2014joining}
---------. 2014. {``Joining Forces: Toward a Unified Account of {LVars}
and Convergent Replicated Data Types.''} In \emph{Workshop on
Determinism and Correctness in Parallel Programming (WoDet '14)}. Salt
Lake City, UT, USA.
\url{https://wodet.cs.washington.edu/wp-content/uploads/2014/02/wodet2014-final1.pdf}.

\bibitem[\citeproctext]{ref-kuper2014freeze}
Kuper, Lindsey, Aaron Turon, Neelakantan R. Krishnaswami, and Ryan R.
Newton. 2014. {``Freeze After Writing: Quasi-Deterministic Parallel
Programming with {LVars}.''} In \emph{Proceedings of the 41st ACM
SIGPLAN-SIGACT Symposium on Principles of Programming Languages (POPL
'14)}, 257--70. ACM. \url{https://doi.org/10.1145/2535838.2535842}.

\bibitem[\citeproctext]{ref-lamport1978time}
Lamport, Leslie. 1978. {``Time, Clocks, and the Ordering of Events in a
Distributed System.''} \emph{Communications of the ACM} 21 (7): 558--65.
\url{https://doi.org/10.1145/359545.359563}.

\bibitem[\citeproctext]{ref-lamport1994tla}
---------. 1994. {``The Temporal Logic of Actions.''} \emph{ACM
Transactions on Programming Languages and Systems} 16 (3): 872--923.
\url{https://doi.org/10.1145/177492.177726}.

\bibitem[\citeproctext]{ref-levin2019computational}
Levin, Michael. 2019. {``The Computational Boundary of a {`Self'}:
Developmental Bioelectricity Drives Multicellularity and Scale-Free
Cognition.''} \emph{Frontiers in Psychology} 10: 2688.
\url{https://doi.org/10.3389/fpsyg.2019.02688}.

\bibitem[\citeproctext]{ref-levin2023bioelectric}
---------. 2023. {``Bioelectric Networks: The Cognitive Glue Enabling
Evolutionary Scaling from Physiology to Mind.''} \emph{Animal Cognition}
26 (6): 1865--91. \url{https://doi.org/10.1007/s10071-023-01780-3}.

\bibitem[\citeproctext]{ref-sporny2025cid}
Longley, Dave, Manu Sporny, Markus Sabadello, Drummond Reed, Orie
Steele, and Christopher Allen. 2025. {``Controlled Identifiers V1.0.''}
W3C Recommendation. Edited by Manu Sporny and Michael B. Jones. World
Wide Web Consortium.
\url{https://www.w3.org/TR/2025/REC-cid-1.0-20250515/}.

\bibitem[\citeproctext]{ref-marlow2011par}
Marlow, Simon, Ryan Newton, and Simon Peyton Jones. 2011. {``A Monad for
Deterministic Parallelism.''} In \emph{Proceedings of the 4th ACM
Symposium on {Haskell}}, 71--82. ACM.
\url{https://doi.org/10.1145/2034675.2034685}.

\bibitem[\citeproctext]{ref-mayfield1995desiderata}
Mayfield, James, Yannis Labrou, and Tim Finin. 1995. {``Desiderata for
Agent Communication Languages.''} In \emph{Proceedings of the AAAI
Spring Symposium on Information Gathering from Heterogeneous,
Distributed Environments}, 122--27. AAAI Press.
\url{https://aaai.org/papers/0024-ss95-08-024-desiderata-for-agent-communication-languages/}.

\bibitem[\citeproctext]{ref-mccarthy1982}
McCarthy, John. 1982. {``Common Business Communication Language.''} In
\emph{Textverarbeitung Und b{ü}rosysteme}, edited by Albert Endres and
Jürgen Reetz. R. Oldenbourg Verlag.
\url{https://www-formal.stanford.edu/jmc/cbcl2.pdf}.

\bibitem[\citeproctext]{ref-meiklejohn2015lasp}
Meiklejohn, Christopher, and Peter Van Roy. 2015. {``Lasp: A Language
for Distributed, Coordination-Free Programming.''} In \emph{Proceedings
of the 17th International Symposium on Principles and Practice of
Declarative Programming (PPDP '15)}, 184--95. ACM.
\url{https://doi.org/10.1145/2790449.2790525}.

\bibitem[\citeproctext]{ref-miller1960plans}
Miller, George A., Eugene Galanter, and Karl H. Pribram. 1960.
\emph{Plans and the Structure of Behavior}. Holt, Rinehart; Winston.
\url{https://books.google.com/books?id=3UgAAAAAMAAJ}.

\bibitem[\citeproctext]{ref-montesi2013choreographic}
Montesi, Fabrizio. 2013. {``Choreographic Programming.''} PhD thesis, IT
University of Copenhagen.
\url{https://fabriziomontesi.com/files/m13_phdthesis.pdf}.

\bibitem[\citeproctext]{ref-oconnor2026cbcl}
O'Connor, Hugo. 2026. {``{CBCL}: Safe Self-Extending Agent
Communication.''} In \emph{2026 {IEEE} Symposium on Security and Privacy
Workshops ({SPW})}, 39--48.
\url{https://doi.org/10.1109/SPW72489.2026.00007}.

\bibitem[\citeproctext]{ref-perez2021attention}
Pérez, Jorge, Pablo Barceló, and Javier Marinkovic. 2021. {``Attention
Is {Turing}-Complete.''} \emph{Journal of Machine Learning Research} 22
(75): 1--35. \url{https://jmlr.org/papers/v22/20-302.html}.

\bibitem[\citeproctext]{ref-rice1953}
Rice, Henry Gordon. 1953. {``Classes of Recursively Enumerable Sets and
Their Decision Problems.''} \emph{Transactions of the American
Mathematical Society} 74 (2): 358--66.
\url{https://doi.org/10.1090/S0002-9947-1953-0053041-6}.

\bibitem[\citeproctext]{ref-sanjuan2020merklecrdts}
Sanjuán, Héctor, Samuli Pöyhtäri, Pedro Teixeira, and Ioannis Psaras.
2020. {``{Merkle-CRDTs}: {Merkle-DAGs} Meet {CRDTs}.''}
arXiv:2004.00107. \url{https://doi.org/10.48550/arXiv.2004.00107}.

\bibitem[\citeproctext]{ref-sassaman2013}
Sassaman, Len, Meredith L. Patterson, Sergey Bratus, and Michael E.
Locasto. 2013. {``Security Applications of Formal Language Theory.''}
\emph{IEEE Systems Journal} 7 (3): 489--500.
\url{https://doi.org/10.1109/JSYST.2012.2222000}.

\bibitem[\citeproctext]{ref-sassaman2011langsec}
Sassaman, Len, Meredith L. Patterson, Sergey Bratus, Michael E. Locasto,
and Anna Shubina. 2011. {``Security Applications of Formal Language
Theory.''} TR2011-709. Dartmouth College, Department of Computer
Science. \url{https://digitalcommons.dartmouth.edu/cs_tr/335/}.

\bibitem[\citeproctext]{ref-sassaman2011halting}
Sassaman, Len, Meredith L. Patterson, Sergey Bratus, and Anna Shubina.
2011. {``The Halting Problems of Network Stack Insecurity.''}
\emph{;Login:} 36 (6): 22--32.
\url{https://www.usenix.org/publications/login/december-2011-volume-36-number-6/halting-problems-network-stack-insecurity}.

\bibitem[\citeproctext]{ref-schwarz1994causal}
Schwarz, Reinhard, and Friedemann Mattern. 1994. {``Detecting Causal
Relationships in Distributed Computations: In Search of the Holy
Grail.''} \emph{Distributed Computing} 7 (3): 149--74.
\url{https://doi.org/10.1007/BF02277859}.

\bibitem[\citeproctext]{ref-searle1985foundations}
Searle, John R., and Daniel Vanderveken. 1985. \emph{Foundations of
Illocutionary Logic}. Cambridge University Press.
\url{https://philpapers.org/archive/SEATFO-7.pdf}.

\bibitem[\citeproctext]{ref-shannon1948communication}
Shannon, Claude E. 1948. {``A Mathematical Theory of Communication.''}
\emph{The Bell System Technical Journal} 27 (3): 379--423.
\url{https://doi.org/10.1002/j.1538-7305.1948.tb01338.x}.

\bibitem[\citeproctext]{ref-shapiro2011crdt}
Shapiro, Marc, Nuno Preguiça, Carlos Baquero, and Marek Zawirski. 2011.
{``Conflict-Free Replicated Data Types.''} In \emph{Stabilization,
Safety, and Security of Distributed Systems (SSS 2011)}, 6976:386--400.
Lecture Notes in Computer Science. Springer.
\url{https://doi.org/10.1007/978-3-642-24550-3_29}.

\bibitem[\citeproctext]{ref-singh1998}
Singh, Munindar P. 1998. {``Agent Communication Languages: Rethinking
the Principles.''} \emph{Computer} 31 (12): 40--47.
\url{https://doi.org/10.1109/2.735849}.

\bibitem[\citeproctext]{ref-singh2011bspl}
---------. 2011. {``Information-Driven Interaction-Oriented Programming:
{BSPL}, the Blindingly Simple Protocol Language.''} In \emph{Proceedings
of the 10th International Conference on Autonomous Agents and Multiagent
Systems (AAMAS)}, 491--98. \url{https://doi.org/10.65109/fzrh4519}.

\bibitem[\citeproctext]{ref-singh2010correctness}
Singh, Munindar P., and Amit K. Chopra. 2010. {``Correctness Properties
for Multiagent Systems.''} In \emph{Declarative Agent Languages and
Technologies VII}, edited by Matteo Baldoni, Jamal Bentahar, M. Birna
van Riemsdijk, and John Lloyd, 5948:192--207. Lecture Notes in Computer
Science. Springer. \url{https://doi.org/10.1007/978-3-642-11355-0_12}.

\bibitem[\citeproctext]{ref-sridhar2025stingray}
Sridhar, Srivatsan, Alberto Sonnino, and Lefteris Kokoris-Kogias. 2025.
{``Stingray: Fast Concurrent Transactions Without Consensus.''}
arXiv:2501.06531v1. \url{https://arxiv.org/abs/2501.06531v1}.

\bibitem[\citeproctext]{ref-tarski1955fixpoint}
Tarski, Alfred. 1955. {``A Lattice-Theoretical Fixpoint Theorem and Its
Applications.''} \emph{Pacific Journal of Mathematics} 5 (2): 285--309.
\url{https://doi.org/10.2140/pjm.1955.5.285}.

\bibitem[\citeproctext]{ref-beckner2009language}
The ``Five Graces Group'', Clay Beckner, Richard Blythe, Joan Bybee,
Morten H. Christiansen, William Croft, Nick C. Ellis, et al. 2009.
{``Language Is a Complex Adaptive System: Position Paper.''}
\emph{Language Learning} 59 (s1): 1--26.
\url{https://doi.org/10.1111/j.1467-9922.2009.00533.x}.

\bibitem[\citeproctext]{ref-thompson2025trustworthiness}
Thompson, Catherine. 2025. {``Trustworthiness in the Digital World.''}
PhD thesis, The University of Melbourne.
\url{https://hdl.handle.net/11343/358151}.

\bibitem[\citeproctext]{ref-wooldridge1998verifiable}
Wooldridge, Michael. 1998. {``Verifiable Semantics for Agent
Communication Languages.''} In \emph{Proceedings of the Third
International Conference on Multi-Agent Systems (ICMAS 1998)}, 349--56.
IEEE. \url{https://doi.org/10.1109/ICMAS.1998.699219}.

\bibitem[\citeproctext]{ref-zhang2026clawworm}
Zhang, Yihao, Zeming Wei, Xiaokun Luan, Chengcan Wu, Zhixin Zhang,
Jiangrong Wu, Haolin Wu, Huanran Chen, Jun Sun, and Meng Sun. 2026.
{``{ClawWorm}: Self-Propagating Attacks Across {LLM} Agent
Ecosystems.''} arXiv:2603.15727v2.
\url{https://arxiv.org/abs/2603.15727v2}.

\end{CSLReferences}
\end{document}